\documentclass[11pt]{article}
\pdfoutput=1
\usepackage{soul}
\usepackage{jheppub}
\usepackage{amsfonts}
\usepackage{array}
\usepackage{amsmath}
\allowdisplaybreaks[4]         
\usepackage{amssymb}   
\usepackage{euscript}       
\usepackage{xcolor}          
\usepackage{tensor}     
\usepackage{caption}
\usepackage{subcaption}   
\usepackage{graphicx}
\usepackage[T1]{fontenc}
\usepackage{float}
\usepackage{cleveref}
\usepackage{comment}
\usepackage{physics}
\usepackage{booktabs}
\usepackage{longtable}

\DeclareRobustCommand{\lrb}[1]{\left[{#1}\right]}
\DeclareRobustCommand{\lrp}[1]{\left({#1}\right)}

\newcommand{\be}{\begin{equation}}
\newcommand{\ee}{\end{equation}}

\allowdisplaybreaks

\title{What is NUT to Love?
\\
Tidal Deformations of Kerr-Taub-NUT Black Holes
}

\author[a,b,c]{Marina David,}
\author[b,c]{Daniel R. Mayerson}
\author[b]{and Miguel Prats Garrido}

\affiliation[a]{Theoretical Physics Department, CERN, 1211 Geneva 23, Switzerland\vspace{0.1cm}}
\affiliation[b]{Institute for Theoretical Physics, KU Leuven,
	Celestijnenlaan 200D, B-3001 Leuven, Belgium \vspace{0.1cm}}
\affiliation[c]{Leuven Gravity Institute, KU Leuven, Celestijnenlaan 200D, B-3001 Leuven, Belgium}

\emailAdd{marina.claudia.david@cern.ch}
\emailAdd{daniel.mayerson@kuleuven.be}
\emailAdd{miguelpratsgar@gmail.com}

\date{\today}
\abstract{
We study dynamical tidal perturbations of rotating black holes by solving the Teukolsky equation in a small-frequency expansion, extending the analytic Mano–Suzuki–Takasugi (MST) formalism to include NUT charges, for all values of spin-$s$ perturbations and harmonic numbers. We show that the presence of the NUT charge leads to qualitatively new behavior in the response function for certain perturbations. We discuss the ambiguities in the tidal response calculation in detail and extract the parts of the tidal response function which are inherently unambiguous. Our computations using the MST approach are complementary to existing approaches; we compare in detail our results with previous literature when available and in certain limits, such as (extremal) Kerr, Schwarzschild, and Taub-NUT.

}

\begin{document}
	\preprint{CERN-TH-2026-333}
	\maketitle
	\flushbottom

	\newpage
	\allowdisplaybreaks

\section{Introduction and Summary}\label{sec:intro}

The response of a celestial object when perturbed by an external tidal deformation leaves a certain gravitational signature that encodes information about its internal structure. This can be codified in so-called \textit{tidal Love numbers} (TLNs), which offer a possible quantitative way to distinguish between compact objects such as black holes, neutron stars, or other as-of-yet hypothetical exotic compact objects (ECOs). It has by now been well established that the conservative part of the (static) Love numbers of four-dimensional black holes in General Relativity (GR), i.e. Schwarzschild and Kerr black holes, is zero \cite{Binnington:2009bb, Damour:2009vw, Kol:2011vg, Gurlebeck:2015xpa, Poisson:2014gka, Pani:2015hfa, Landry:2015zfa, LeTiec:2020bos, Chia:2020yla, LeTiec:2020spy,Bhatt:2023zsy}, and an underlying symmetry has been discovered that explains this vanishing \cite{Hui:2021vcv,Hui:2022vbh, BenAchour:2022uqo,Berens:2022ebl,Katagiri:2022vyz,Sharma:2024hlz,Kehagias:2024rtz, Gounis:2024hcm, Lupsasca:2025pnt}.

While the static (i.e. zero-frequency) and conservative part of the tidal deformation of such black holes vanish, the finite-frequency tidal response displays a more rich structure; the dynamical Love numbers of black holes in general do not vanish \cite{Chia:2020yla,Bhatt:2024rpx,Charalambous:2021mea,Bhatt:2023zsy,Bhatt:2024yyz,Perry:2023wmm} and are more technically challenging to compute. 
One approach to compute the tidal response from black hole perturbation theory uses an analytic expansion in the small-frequency limit. This method builds on the seminal work of Mano, Suzuki, and Takasugi (MST), who obtained an analytic solution to the radial Teukolsky equation for Kerr black holes as a series expansion in $a \omega$ where $a$ is the spin parameter and $\omega$ is the frequency \cite{Mano:1996mf,Mano:1996vt,Mano:1996gn}. This method has since been used to compute the dynamical Love numbers \cite{Charalambous:2021mea,Ivanov:2022hlo, Saketh:2023bul, Chakraborty:2026dox}; a refined version of MST for perturbations of Kerr at extremality \cite{Casals:2018eev} was used to compute the dynamical Love numbers in the extremal limit \cite{Perry:2024vwz}.

Intrinsic ambiguities arise when calculating the dynamical Love numbers in a small-frequency expansion in black hole perturbation theory. These can be resolved by a careful matching of the results from black hole perturbation theory to the ones from the worldline effective field theory (EFT) approach, where the Love numbers appear as corrections to the point-particle approximation. These finite size effects give details about the internal structure, such as the dynamical response of one object to another in a binary system. The results from MST calculations have recently been matched with the worldline EFT approach \cite{Kobayashi2025}.

\medskip

Here, we add to this work by presenting the first calculation of dynamical Love numbers for Kerr-Taub-NUT black holes. We do not perform an explicit matching with a worldline EFT, but instead restrict ourselves to the guaranteed ambiguity-free parts of the response.

\medskip

The Kerr-Taub-NUT spacetime is a vacuum solution to general relativity, and an extension of the asymptotically flat Kerr black hole to include a so-called NUT charge. However, this charge --- also sometimes called a ``gravitomagnetic charge'' --- breaks asymptotic flatness. The Kerr-Taub-NUT solution is still a Petrov type D spacetime, so it admits a Teukolsky master equation determining its perturbations; this was derived in \cite{Lee:2023jfi}. Although the inclusion of NUT charges modifies the asymptotic structure, the mass and spin multipoles of a spacetime with NUT charge can still be defined in the same way as for asymptotically flat spacetimes \cite{Mukherjee:2020how}. The resulting multipolar structure of Kerr-Taub-NUT is quite different from Kerr, see Section \ref{sec:KTN metric} and \cite{Mukherjee:2020how}. As TLNs essentially govern the change in multipolar moments due to an external perturbation, it is of interest to understand how the NUT charge affects these quantities. We calculate the Love numbers for such generic black holes, highlighting the novel features that arise when the black hole carries both spin and NUT-charge.

\medskip

To compute tidal deformations, one studies linear spin-$s$ perturbations encoded in the Teukolsky master variable $\Phi_s$, which contains information about the perturbation due to scalar ($s=0$), electromagnetic ($s=\pm1$), and gravitational ($s=\pm2$) fields. In Petrov type D spacetimes, the equation governing $\Phi_s$ is separable, yielding the radial Teukolsky equation, which can be solved via the MST formalism. Once a matched asymptotic expansion is performed between the  \emph{near zone} $\omega r \ll 1$ with purely ingoing boundary conditions at the horizon, and the \emph{far zone} $r \gg r_+$ (where $r_+$ is the black hole horizon), the tidal response is read off directly from an intermediate zone, where both the expansions from the near zone and far zone  are valid. In this region, the spin-$s$ perturbation $\Phi_{s}$ admits an asymptotic expansion of the form
\begin{align} \label{eq:schematicradialexpansion}
	\Phi_{s} \sim \left(\frac{r}{r_0}\right)^{l-s}\left(1+\dots\right) + \left(\frac{r}{r_0}\right)^{-l-s-1}\left(1+\dots\right)\left({}_s\mathcal{F}_{lm}(\omega) + \dots \right)\,,
\end{align}
where $s$ is the spin of the field, $l$ is the harmonic number and $r_0$ is a reference scale. The dots indicate subleading terms in the asymptotic expansion. The first series with growing mode $r^{l-s}$ corresponds to the external tidal field while the second series expansion starting at $r^{-l-s-1}$ is the response induced by the source. Factoring out the leading coefficient of the growing mode, the (naive) response function is then given by ${}_s\mathcal{F}_{lm}$. This response function encodes both the conservative and dissipative response in its respectively real and imaginary parts. Typically, this response function is calculated and expressed in a low-frequency expansion (i.e. expanding in $M\omega$); the static ($\omega=0$) part is the well-known static \emph{tidal Love numbers}, whereas the finite-frequency part is called the dynamical Love numbers.

There are many subtleties hidden in the naive definition \eqref{eq:schematicradialexpansion} for the response function, especially in the finite frequency part, which have recently been studied and understood in greater detail \cite{Kobayashi2025,Ivanov:2022hlo,Saketh:2023bul,Katagiri:2024wbg,Combaluzier--Szteinsznaider:2025eoc,Rodriguez:2026iot,Chakraborty:2026qru}; we discuss these in Section \ref{sec:AmbiguitiesResponseFunction}. First of all, for integer values of $l$ and $s$, the source and response expansions in \eqref{eq:schematicradialexpansion} are not cleanly separable; the subleading terms in the asymptotic expansion of the first term $r^{l-s}$ may contribute at the same order as the series expansion of the second term $r^{-l-s-1}$, thus making it ambiguous how to split the function into source and response.
 This is typically resolved by performing an analytic continuation in the harmonic number $l$, which allows one to unambiguously disentangle the two; only once the response function has been calculated for general $l$ does one then analytically continue back to integer $l$. This analytic continuation procedure is natural within the MST formalism where $l$ is replaced with the renormalized angular momentum $\nu$, as we will see in Section \ref{subsection:Analytical solutions to the radial equation}.

The response function as defined in \eqref{eq:schematicradialexpansion} can also admit pieces which depend logarithmically on the radial coordinate, i.e.
\be \label{eq:logrunning} {}_s\mathcal{F}_{lm} \sim\, _s\beta_{lm} \log (r/r_0)\,.\ee
The presence of such a term indicates the running of the tidal coupling with an energy scale; in the worldline EFT perspective, the coefficient $_s\beta_{lm}$ can be identified with the beta function associated to the renormalization group flow of the tidal coupling \cite{Kol:2011vg,Kobayashi2025,Saketh:2023bul,Rodriguez:2026iot,Chakraborty:2026qru}.

 Separately, the two linearly independent solutions of the radial Teukolsky equation found via MST develop divergences once we analytically continue back the harmonic number $l$ to integer values. These divergences are non-physical as they cancel in the full solution, and so the solution remains well-defined \cite{Kobayashi2025}; however, the naive extraction of the response as in \eqref{eq:schematicradialexpansion} will thus result in a divergent response function. Removing these divergences is analogous to choosing a renormalization scheme; the final result will thus depend on the choice of scheme. This is also related to the presence of the logarithmic term --- in renormalization-type language, the renormalization and removal of the divergences in the response function is ultimately tied to the logarithmic running of the response function in \eqref{eq:logrunning}, see \cite{Kobayashi2025}.
 
 Finally, the expansion \eqref{eq:schematicradialexpansion} is also ambiguous under a rescaling of the radial coordinate. As understood in \cite{Kobayashi2025}, this can rescale the response function as ${}_s\mathcal{F}_{lm}\rightarrow {}_s\mathcal{F}_{lm}(1 + n_1 (M\omega) + n_2 (M\omega)^2+\cdots)$. This ambiguity implies that only leading order (in $M\omega$) terms in the response function are unambiguous when calculated in black hole perturbation theory. To be able to match the subleading order terms, an explicit matching with an EFT calculation must be performed, matching the radial expansions from the black-hole perturbation theory calculation and the EFT calculation.
 
 Ultimately, what we are able to unambiguously calculate --- without referring to any explicit EFT matching --- are the leading-order contributions (in the low-frequency $M\omega$ expansion) to the tidal response function, both in the finite and logarithmic contributions. We refer the reader to Section \ref{sec:AmbiguitiesResponseFunction} for a more detailed discussion of all these subtleties in computing the tidal response function.

\medskip

Using a modified version of the MST solution for Kerr, we obtain the solution to the Teukolsky perturbation equation of Kerr-Taub-NUT as a series expansion in $a\omega$ and $n\omega$, where $n$ is the NUT charge. For generic Kerr-Taub-NUT black holes, we derive the explicit form of the response function for arbitrary values of spin and harmonic numbers and extract the unambiguous finite and logarithmic parts up to quadratic order in the frequency. For certain cases, we also report on the unambiguous logarithmic-squared terms at third and fourth order in the expansion. Interestingly, the tidal response has a qualitatively different behavior in terms of powers of $M\omega$, depending on which of $|m|$ and $|s|$ is larger, where $m$ and $s$ are respectively the azimuthal number and spin of the perturbation.
We consider various limits of our results and compare them with the literature where available. This includes the Schwarzschild limit, where both the rotation parameter and the NUT charge vanish, as presented in Table~\ref{tab:Schwarzschild Love Numbers}.
 
Additionally, we consider taking the extremal limit $a \to M$ of our results. Technically, quantum corrections become large as one approaches this critical value \cite{Iliesiu:2020qvm}, leading to the definition of quantum Love numbers \cite{Bhattacharjee:2026nmo,Cano:2026scd}. It is therefore more appropriate to consider the near-extremal limit when addressing the quantum aspects of Love numbers, though this lies beyond the scope of the present work. However, for the sake of comparison with previous results in the literature, we take the exact extremal limit while also setting the NUT charge to zero. The low-frequency expansion of the Teukolsky equation at extremality was derived in \cite{Casals:2018eev}, and the dynamical Love numbers were subsequently computed in \cite{Perry:2024vwz}. Alternatively, one can take the smooth limit to extremality directly from our final response function. The two approaches give a matching unambiguous logarithmic running of the Love numbers while the finite parts are not comparable as they are scheme-dependent.

Recent work has suggested that the Love numbers for Kerr-Taub-NUT black holes can be obtained from those of Kerr simply by replacing the horizon radius with its modified value in the presence of a non-zero NUT charge \cite{Perry:2023wmm}, i.e. in our notation this means $\kappa_{\rm Kerr} \rightarrow \kappa_{\rm KTN}$. We show that, while this is true for the leading-order static part of the Love number $k^{(0)}$ for all $m$, it fails in general, specifically for (i) the leading-order logarithmic running $\beta^{(1)}$ when $\sigma\neq 0$ e.g. $0<|m|<|s|$, (ii) for the leading-order $\log^2$ term $\mathcal{B}^{(2)}$, and (iii) when $m=0$ for $k^{(1)}$ and $\beta^{(2)}$, which are the leading-order non-zero terms when $m=0$. We summarize these cases below in Section \ref{sec:Summary}.

\medskip

This paper is organized as follows. In Section~\ref{sec:ReviewofKNUTBH}, we review the Kerr-Taub-NUT metric and the Teukolsky master equation governing spin-$s$ perturbations. Following separation of variables, we present the angular equation alongside the eigenvalue expansion in the low-frequency limit and show how the inclusion of the NUT charge affects the solution and corresponding eigenvalues in a non-trivial way. We also discuss how the solutions to the radial equation are expressed as infinite sums of hypergeometric functions. In Section \ref{sec:dynamicalLovenumbers}, we discuss how these solutions can be used to extract tidal response functions of the black holes considered, carefully discussing the subtleties mentioned above that arise in this procedure; ultimately, we compute the response functions in the low-frequency expansions and furthermore examine our results in various limits, including the cases of Schwarzschild, Taub-NUT, and extremal Kerr, and compare our findings with results in the literature where available.

\subsection{Summary and conclusion}\label{sec:Summary}
In this work, we have extended the MST formalism, originally developed for Kerr black holes \cite{Mano:1996gn, Mano:1996vt, Mano:1996mf}, to include a nonzero NUT charge. This allows us to solve the radial Teukolsky equation \eqref{eq:Teukolsky Radial Equation Kerr-NUT} as an infinite sum of hypergeometric functions in the small-frequency limit and study spin-$s$ perturbations of Kerr-Taub-NUT black holes.

We obtain the solution to the Teukolsky perturbation equation for Kerr-Taub-NUT spacetimes (with mass $M$, spin parameter $a$, and NUT charge $n$), as a series expansion in $a\omega$ and $n\omega$. This procedure is described in Section \ref{sec:ReviewofKNUTBH}, and in particular the angular separation constants are given in \eqref{eq:Angular Eigenvalues Teukolsky KTN}, and the final, full solutions to the resulting radial Teukolsky equation are given in \eqref{eq:Radial Ingoing Solution Coulomb Basis}, \eqref{eq:Knu Coefficient}, and \eqref{eq:Radial Coulomb Solution}, with the $a^\nu_j$ coefficients determined by the recurrence relation \eqref{eq:Recurrence Relation Coefficients}. The solutions to this recurrence relation are then given in \eqref{eq:acoeffs} as a perturbative expansion in $\epsilon=2M\omega$.

Writing the full response function as \eqref{eq:responsedefinition} and \eqref{eq:responsedefinition2} given by
\begin{align}
	{}_s\mathcal{F}_{lm} &\equiv {}_s\mathcal{F}_{lm}^{(0)} + \epsilon {}_s\mathcal{F}_{lm}^{(1)} + \epsilon^2 {}_s\mathcal{F}_{lm}^{(2)} +\mathcal{O}(\epsilon^3)\,,\\
	\quad {}_s\mathcal{F}_{lm}^{(i)} &= {}_sk_{lm}^{(i)} + {}_s\beta_{lm}^{(i)} \log \left(\frac{r}{2M\kappa}\right) + {}_s\mathcal{B}_{lm}^{(i)} \log^2 \left(\frac{r}{2M\kappa}\right)\,,
\end{align}
where $\kappa = M^{-1}\sqrt{M^2- a^2+n^2}$, $\gamma = a/(r_+-r_-)$, $\xi=n/M$, and $\chi=a/M$,
we find the fully general Kerr-Taub-NUT tidal response function coefficients \eqref{eq:KTNstaticnonLog} and \eqref{eq:KTNlinearLog1}:
\be \label{eq:summary-generalKTN}
\begin{aligned}
		{}_s k_{lm}^{\mathrm{KTN},(0)} &= \frac{(-1)^{l+s+1} \kappa^{2l+1}(l-s)! (l+s)! \Gamma \left(l+1+2im \gamma\right)}{2(2 l)!(2l+1)! \Gamma \left(2im\gamma-l\right)}\, ,\\
	{}_s\beta^{\mathrm{KTN},(1)}_{lm}   &= -2(i+\sigma \xi) {}_s k_{lm}^{\mathrm{KTN},(0)}\,,
\end{aligned}\ee
where $\sigma$, as given in  \eqref{eq:sigmacases}, is
\begin{align}
	\sigma = \begin{cases} 
		0 &  |m| > |s| \quad \text{or} \quad |m|=|s| \quad \text{and} \quad s\bar{s}<0\,, \\
		\operatorname{sgn}(s) & |m| < |s| \,, \\
		\operatorname{sgn}(\bar{s}) & |m|=|s| \quad \text{and} \quad s\bar{s}\geq 0\,,
	\end{cases}
\end{align}
with $\bar{s} = 2 n\omega$.
These are the leading-order non-zero finite and logarithmic pieces of the response function and thus the only ones that can unambiguously be extracted without a matching EFT calculation, as discussed above and in more detail in Section \ref{sec:AmbiguitiesResponseFunction}. These agree with the known results for Kerr when the NUT charge vanishes ($n=0$).

In certain special cases, the above expressions \eqref{eq:summary-generalKTN} vanish; for these cases, a higher-order term can also be extracted unambiguously using our methods. One such case is when $m=0$, for which we find:
\begin{align}
	{}_{s}k_{l,m=0}^{\mathrm{KTN},(1)} &= \left(i(1+\kappa+\xi^2)+\sigma \xi \kappa\right)\frac{ (-1)^s\kappa^{2l}(l!)^2 (l+s)!(l-s)!}{2(2 l)!(2l+1)!}\,,
	\\
	{}_{s}\beta_{l,m=0}^{\mathrm{KTN},(2)} &= 
	-(i+\sigma \xi)\left(i\left(1+\xi ^2\right)+\sigma \xi \kappa\right)\frac{(-1)^s\kappa^{2l}(l!)^2 (l+s)! (l-s)!}{(2 l)! (2 l+1)!} \,.
\end{align}
Note that the leading-order part of ${}_{s}k_{l,m=0}^{\mathrm{KTN},(1)}$ also has a non-zero \emph{conservative} (i.e. real) part proportional to $ \sigma\xi\kappa$, which is qualitatively different than for Kerr at $m=0$.

The expressions \eqref{eq:summary-generalKTN} also vanish in the non-rotating $a=0$ limit. In this case, i.e. for the Taub-NUT black hole, the leading order expressions for the finite and logarithmic terms are \eqref{eq:TaubNUTlinear} and \eqref{eq:TaubNUTlogquadratric}:
\begin{align}
	{}_{s}k_{l}^{\mathrm{Taub-NUT},(1)} &= \left(i(1+\kappa+\xi^2)+\sigma \xi \kappa\right)\frac{ (-1)^s \kappa^{2l}(l!)^2 (l+s)!(l-s)!}{2(2 l)!(2l+1)!}\,,\\
	{}_{s}\beta_{l}^{\mathrm{Taub-NUT},(2)} &= -(i+\sigma \xi)\left(i\left(1+\xi ^2\right)+\sigma \xi \kappa\right)\frac{(-1)^s\kappa^{2l}(l!)^2 (l+s)! (l-s)!}{(2 l)! (2 l+1)!}\,,
\end{align}
where we have suppressed the azimuthal $m$ index.
These results agree with the known Schwarzschild expressions when $n=0$; a detailed comparison with the literature is given in Section \ref{subsection:RunningFromLove}. For $n\neq 0$, these generalize the known expressions to a finite NUT charge; note again the non-zero \emph{conservative} part of ${}_{s}k_{l}^{\mathrm{Taub-NUT},(1)}$ which is not present for $n=0$.
Also, note that ${}_{s}\beta_{l}^{(2)}\neq -i \, {}_{s}k_{l}^{(1)}$; this equality held for Schwarzschild \cite{Combaluzier--Szteinsznaider:2025eoc}, but is clearly broken with a finite NUT charge.\footnote{Of course, this relation is also broken with non-zero rotation (Kerr), i.e. as long as $\kappa\neq 1$. Here, we show explicitly that the relation is \emph{not} a consequence of the absence of rotation.}

The leading-order $\log^2$ term can appear at $\mathcal{O}(\epsilon^2)$, $\mathcal{O}(\epsilon^3)$, or $\mathcal{O}(\epsilon^4)$. In general, if the leading log coefficient is $\beta^{(n)}$, and to leading order $\delta = \Delta l_i \epsilon^i$ (with $\Delta l_i$ given in \eqref{eq:Renormalized Angular Momentum}), then the leading-order $\log^2$ term is $\mathcal{B}^{(n+i)} = -\Delta l_i \beta^{(n)}$. Specifically, we have \eqref{eq:KTNquadLog2}, \eqref{eq:KTNquadLogsigma0}, \eqref{eq:m0quadlog}, \eqref{eq:TaubNUTquadlog}, and \eqref{eq:Schwquadlog}:
\begin{align}
 {}_{s}\mathcal{B}_{lm}^{(2)} &= -\sigma\xi\, {}_s \beta_{lm}^{(1)}\,, & (m\neq 0,\sigma\xi\neq0)\,,\\
 {}_{s}\mathcal{B}_{lm}^{(3)} &= -\Delta l_2\,  {}_s \beta_{lm}^{(1)}\,, & (m\neq 0, \sigma\xi = 0)\,,\\
 {}_{s}\mathcal{B}_{lm}^{(3)} &= -\sigma\xi\, {}_s \beta_{lm}^{(2)}\,, & (m=0 \text{ or Taub-NUT with } \sigma\xi\neq0)\,,\\
 {}_{s}\mathcal{B}_{lm}^{(4)} &= -\Delta l_2 \, {}_s \beta_{lm}^{(2)}\,, & (\text{Taub-NUT/Schwarzschild with } \sigma=0,\text{ or Kerr with }m=0)\,.
 \end{align}
This agrees with the known result for Schwarzschild \cite{Solon:2026ubm} for zero NUT charge.

\medskip

A next natural step would be to match our results with an EFT computation. So far, the bulk of the literature has been geared towards performing this matching for Schwarzschild black holes, since this is less technically challenging than for rotating black holes.

Another direction worth pursuing is to consider other exact solutions of GR, such as the C-metric which describes an accelerating black hole \cite{Plebanski:1976gy}. Although the perturbations of spin-$s$ in this spacetime have been studied in \cite{Kofron:2015gli,Kofron:2016dyk}, the geometry is much richer than that of Kerr or Kerr-Taub-NUT. In particular, the spacetime has a conformal boundary that is angular dependent and like Kerr-Taub-NUT, the geometry of the C-metric is not asymptotically flat. There is also an acceleration horizon present, which makes defining an asymptotic observer that reads off the response coefficients conceptually and technically challenging.

Understanding how the response function changes in theories beyond GR is of phenomenological interest. There has been recent work on computing tidal perturbations of nonrotating black holes and neutron stars \cite{Cardoso:2017cfl,Yazadjiev:2018xxk,Cardoso:2018ptl,Chakravarti:2018vlt,Cai:2019npx,DeLuca:2022tkm,Katagiri:2023umb,Katagiri:2024fpn,Chakraborty:2024gcr,Barbosa:2025uau,Diedrichs:2025vhv,Cano:2025zyk}. In an EFT extension of GR, there has been work on computing the beta function for spherically symmetric black holes \cite{Cano:2025zyk}. Extending this to rotating black holes is technically challenging and we hope to report on this soon.

\section{Perturbations of Kerr-Taub-NUT black holes} \label{sec:ReviewofKNUTBH}

In this Section, we review the Kerr-Taub-NUT black hole and its properties, and construct the general solution to the Teukolsky equation which governs the perturbations of this metric.

\subsection{The Kerr-Taub-NUT black hole} \label{sec:KTN metric}

The Kerr-Taub-NUT spacetime is a type-D solution to Einstein's equations, with line element given by
\begin{equation}
	\begin{aligned}
		ds^2 = &-\frac{\Delta}{\Sigma}\left[dt - \left(a \sin^2\theta - 2n(\cos\theta + C)\right)d\phi\right]^2 + \frac{\Sigma}{\Delta}dr^2 \\
		&+ \Sigma d\theta^2 + \frac{\sin^2\theta}{\Sigma}\left[adt - \left(r^2 + n^2 + a^2 - 2anC\right)d\phi\right]^2\,,
		\label{eq:Kerr-NUT Metric}
	\end{aligned}
\end{equation}
where
\begin{equation}
	\begin{aligned}
		\Sigma  & = r^2 + \left(a \cos\theta + n\right)^2, \quad \Delta  & = r^2 - 2Mr + a^2 - n^2\,.
		\label{eq:Metric Functions Kerr-NUT}
	\end{aligned}
\end{equation}
The parameter $M$ denotes the mass of the black hole, and $a = J/M$, where $J$ is the angular momentum. The inner and outer horizons can be found by solving $\Delta=0$, which gives
\begin{align} \label{eq:horizonvalues}
    r_{\pm} = M \pm \sqrt{M^2-a^2+n^2}\,.
\end{align}
The Kerr-Taub-NUT metric generalizes the Kerr metric by introducing two additional parameters: the NUT charge $n$, often interpreted as a gravitomagnetic charge \cite{Bini:2003sy,Bini:2003bm}, and $C$, which determines the location of string singularities along the symmetry axis.
The metric \eqref{eq:Kerr-NUT Metric} reduces to the Kerr metric by setting $n = 0$, and to the Schwarzschild solution if both $n$ and $a$ are set to zero.
Unlike the case for Kerr, asymptotically $g_{t\phi}$ does not vanish,
\begin{equation}\label{eq:NUTgtphi}
	\lim_{r \to \infty}{g_{t\phi}} = -2 n(\cos\theta + C)\,,
\end{equation}
which implies that the metric deviates from spherical symmetry at radial infinity, and thus the Kerr-Taub-NUT spacetime is not asymptotically flat.

There are two string-like singularities located along the axis of symmetry.
These singularities have two classical interpretations.
The first was proposed by \cite{Misner:1963fr}, who introduced a periodic time coordinate to eliminate the singularity, although at the cost of introducing closed timelike curves and a real-valued frequency fixed by an integer and the NUT charge. The second interpretation was suggested by \cite{Bonnor:1969ala}, who described these singularities as two massless rotating rods that can be distributed differently along the axis of symmetry by adjusting the parameter $C$.
For instance, one of the strings can be removed by setting $C = \pm 1$, eliminating the string toward the north pole ($\theta = 0$) or the south pole ($\theta = \pi$) of the symmetry axis, respectively \cite{Lee:2023jfi}. This interpretation also allows for a small-frequency expansion as the frequency is now continuous.

This second approach was further explored by Manko and Ruiz \cite{Manko:2005nm}, who demonstrated that the total angular momentum of the spacetime becomes infinite unless $C$ is set to zero.
When $C = 0$, the two strings are symmetrically distributed along the axis of symmetry, and the diverging angular momentum of the two semi-infinite strings is antiparallel and equal in absolute value, resulting in their exact cancellation.
This choice of $C=0$ appears to be the most physically reasonable, as it ensures that the spacetime's total angular momentum remains finite. We will set $C=0$ explicitly starting in the MST procedure below.

In principle, the usual definitions of mass and current multipoles depend on the asymptotic flatness of the spacetime, either through a conformal rescaling into a compact spacetime in the Geroch-Hansen definition of multipoles \cite{Geroch:1970cd,Hansen:1974zz}, or through an asymptotic expansion of the metric in so-called ACMC coordinates \cite{Thorne:1980ru} --- both methods generate equivalent definitions of multipoles for vacuum \cite{1983GReGr..15..737G} and non-vacuum spacetimes (under mild conditions) \cite{Mayerson:2022ekj}. However, it has been shown that the Kerr-NUT spacetimes with $C=0$ break asymptotic flatness in a mild enough manner to still allow for the definition and extraction of Geroch-Hansen multipoles \cite{Mukherjee:2020how}.\footnote{It is in principle still an open question whether the ACMC method generalizes as well to Kerr-NUT spacetimes, although some preliminary results indicate this would only require a mild adjustment to the ACMC-coordinate expansion \cite{jefmathesis}.} It was found that the mass and current multipoles $M_\ell$ and $S_\ell$ can be written as \cite{Mukherjee:2020how}:
\be M_\ell + i S_\ell = (M-i n)(ia)^\ell \,.\ee
In the ACMC formalism, the mass multipoles $M_\ell$ are related to the $1/r$ expansion of $g_{tt}$, where $M_0=M$ is the mass of the spacetime; and the current multipoles $S_\ell$ are related to the $1/r$ expansion of $g_{t\phi}$, with  $S_1$ the angular momentum of the spacetime.
The breaking of asymptotic flatness \eqref{eq:NUTgtphi} is essentially the statement that $S_0\neq 0$.

\subsection{Teukolsky master equation}
\label{subsection:Teukolsky master equation}

In the Newman-Penrose formalism, spin-$s$ perturbations of the Kerr-Taub-NUT background lead us to the Teukolsky master equation, derived in \cite{Bini:2003sy} and generalized to arbitrary $C$ in \cite{Lee:2023jfi}. The result is
\begin{equation} 
    \begin{split}
        &\left(\lrp{a \sin\theta - 2n(\cos\theta + C)\csc\theta}^2 - \frac{(r^2 + a^2 + n^2 - 2anC)^2}{\Delta}\right)\frac{\partial^2}{\partial t^2}\Phi_s + \frac{1}{\sin\theta} \frac{\partial}{\partial \theta}\bigg(\sin\theta \frac{\partial}{\partial \theta}\Phi_s\bigg)\\
        &+ \left({2a\bigg(1 - \frac{r^2 + a^2 + n^2 - 2anC}{\Delta}\bigg) - 4n(\cos\theta + C)\csc^2\theta}\right)\frac{\partial^2}{\partial t \partial \phi}\Phi_s + \left(\frac{1}{\sin^2\theta} - \frac{a^2}{\Delta}\right)\frac{\partial^2}{\partial \phi^2}\Phi_s\\
        & + 2s\left(\frac{a(r-M)}{\Delta} + \frac{i \cos\theta}{\sin^2\theta}\right)\frac{\partial}{\partial \phi}\Phi_s + 2s\left(\frac{M(r^2 - a^2 - n^2 + 2anC) + 2n(n-aC)r}{\Delta}-i a\cos\theta
        \right. \\ & \left. 
        \vphantom{\frac{M(r^2 - a^2 - n^2 + 2anC) + 2n(n-aC)r}{\Delta}- r} 
        - r - \frac{2in}{\sin \theta}(\csc\theta + C \cot\theta)
        \right)\frac{\partial}{\partial t}\Phi_s + \Delta^{-s} \frac{\partial}{\partial r}\bigg(\Delta^{s+1} \frac{\partial}{\partial r}\Phi_s\bigg)  + (s-s^2 \cot^2\theta)\Phi_s = 4\pi \Sigma T_s \,.
    \end{split}
    \label{eq:Teukolsky Master Equation Kerr-NUT}
\end{equation}
The metric functions $\Delta$ and $\Sigma$ are defined in \eqref{eq:Metric Functions Kerr-NUT}, and $T_s$ is the source term, which we set to zero. The master equation \labelcref{eq:Teukolsky Master Equation Kerr-NUT} is separable, and we can decompose $\Phi_s$ as
\begin{equation}
    \Phi_s(t,r,\theta,\phi) = \int \dd \omega e^{-i\omega t} \sum_{l=\abs{s}}^\infty \sum_{m=-l}^{+l} e^{i m \phi} S_{l m \omega}^s(\theta) R_{lm\omega}^s(r)\,.
    \label{eq:Teukolsky Mode Decomposition}
\end{equation}
The corresponding angular and radial equations are then given by
\begin{align}
\label{eq:Teukolsky Angular Equation Kerr-NUT}      &\frac{1}{\sin\theta} \frac{d}{d\theta} \bigg(\sin\theta \frac{d}{d\theta} S (\theta)\bigg) + \left(   - \omega^2\lrp{a \sin\theta - 2n(\cos\theta + C)\csc\theta}^2 - \frac{(m + s \cos\theta)^2}{\sin^2\theta} \right. \\
    \nonumber   & - \frac{4n(\cos\theta + C)}{\sin^2\theta}m\omega + s + 2ma\omega \left. - 2\omega s \lrp{a \cos\theta + 2n \csc\theta(\csc\theta + C \cot\theta)}  \vphantom{- \frac{(m + s \cos\theta)^2}{\sin^2\theta}} + \lambda \right)S(\theta) = 0\,,
\end{align}
and
\begin{align}
\label{eq:Teukolsky Radial Equation Kerr-NUT}       &\Delta^{-s+1} \frac{d}{dr} \left(\Delta^{s+1} \frac{d}{dr} R(r) \right) + \left\{\lrp{\omega(r^2 + a^2 + n^2 - 2anC) - am}^2 + 4is\omega r \Delta \right. \\ 
\nonumber & \left.
        -2is\omega\lrp{M(r^2 - a^2 - n^2 + 2anC) + 2n(n-aC)r + r\Delta} + 2isma(r-M)  - \lambda \Delta \right\} \, R(r) = 0\,,
\end{align}
where we have dropped the subscripts and superscripts from $S(\theta)$ and $R(r)$ for clarity. When the NUT charge vanishes, spin-weighted spheroidal harmonics solve the angular equation \labelcref{eq:Teukolsky Angular Equation Kerr-NUT}. In general, the separation constants $\lambda$ are not known in closed form, but they can be computed perturbatively in powers of $a\omega$, following the approach of Teukolsky and Press \cite{Press:1973zz}. When a non-zero NUT charge is present, these eigenvalues can still be obtained, as detailed below in \Cref{subsection:Angular equation and eigenvalue expansion}; however, solving the angular problem now requires a double expansion in both $a\omega$ and $n\omega$.

\subsection{Angular equation and eigenvalue expansion}
\label{subsection:Angular equation and eigenvalue expansion}

We recast the angular equation \labelcref{eq:Teukolsky Angular Equation Kerr-NUT} into a more compact form:

\begin{equation}
\begin{split}
\bigg[(1-x^2)\frac{d^2}{dx^2} - 2x\frac{d}{dx} + a^2\omega^2 x^2 - \frac{\hat{s}^2 + \bar{m}^2 + 2\hat{s}\bar{m}x}{1-x^2} - 2a\omega x(\hat{s} - 2\bar{s})  \\ + s(s+1) + \bar{s}^2 + 2 {\bar{m}}a\omega - a^2\omega^2 + \lambda \bigg] S(x) = 0\,,
\end{split}
\label{eq:Angular Equation Compact}
\end{equation}
where $x = \cos\theta$ and
\begin{equation}
\bar{s} = 2n\omega\,, \qquad \bar{m} = m + \bar{s}C \,, \qquad \hat{s} = (s + \bar{s})\,.
\label{eq:Effective Spin and Azimuthal Parameters}
\end{equation}
In what follows, we set $C = 0$ so that also $\bar{m} = m$, which is required for the total angular momentum of the Kerr-Taub-NUT spacetime to remain finite, as discussed in Section~\ref{sec:KTN metric}. We first define the differential operators
\begin{equation}
\begin{split}
L_0(x) &\equiv (1-x^2)\frac{d^2}{dx^2} - 2x\frac{d}{dx} - \frac{\hat{s}^2 + m^2 + 2\hat{s}mx}{1-x^2} + {s(s+1)+\bar{s}^2}\,, \\
L_1(x) &\equiv - 2a\omega x(\hat{s} - 2\bar{s}) {+ 2ma\omega - a^2\omega^2} + a^2\omega^2 x^2\,.
\end{split}
\label{eq:Differential Operators L0 L1}
\end{equation}
In terms of these operators, the angular equation \labelcref{eq:Angular Equation Compact} takes the form
\begin{equation}
\left[L_0(x) + L_1(x)\right] S(x) = -\lambda S(x)\,.
\label{eq:Angular Perturbation Equation Compact}
\end{equation}
All dependence on the rotation parameter appears in $L_1(x)$. In this way, we may solve the angular equation perturbatively for $a\omega \ll 1$. For now, our results remain exact in $n\omega$. Then, the eigenvalues are expanded accordingly
\begin{align}
	\lambda = \lambda_0 + a \omega \lambda_1 + a^2 \omega^2 \lambda_2 + \dots \,,
\end{align}
and $\lambda_{i}$ are to be determined and in general depend on $n\omega$. 
At zeroth order, $L_1 = 0$, which results in the Sturm-Liouville eigenvalue problem
\begin{equation}
L_0(x)S(x) = -\lambda_0 S(x)\,,
\label{eq:Zeroth Order Sturm Liouville}
\end{equation}
or explicitly,
\begin{equation}
(1-x^2)\frac{d^2 S}{dx^2} - 2x\frac{dS}{dx} - \left[\frac{\hat{s}^2 + m^2 + 2\hat{s}mx}{1-x^2}\right] S(x) + \left(\lambda_0 + { s(s+1)+ \bar{s}^2}\right) S(x) = 0\,,
\label{eq:Zeroth Order Angular Equation Explicit}
\end{equation}
whose solutions require careful treatment because $\hat{s} \notin \mathbb{Z}$. 

\subsubsection*{Behavior near the poles}

The angular equation \eqref{eq:Zeroth Order Angular Equation Explicit} has two regular singular points at $x = \pm 1$.\footnote{Dividing \labelcref{eq:Zeroth Order Angular Equation Explicit} by $(1-x^2)$ to isolate the second derivative reveals two regular singular points at $x = \pm 1$. Near these points, the solutions behave as $S(x) \sim (1-x)^\mu$ as $x \to 1$ and $S(x) \sim (1+x)^\zeta$ as $x \to -1$, where $\mu$ and $\zeta$ are the indicial exponents at $x = 1$ and $x = -1$, respectively.} To determine the asymptotic behavior of the solutions near the poles via the Frobenius method, we decompose the bracket term into partial fractions:
\begin{equation}
\frac{\hat{s}^2 + m^2 + 2\hat{s}mx}{1-x^2} = \frac{(m+\hat{s})^2}{2(1-x)} + \frac{(m-\hat{s})^2}{2(1+x)}\,.
\label{eq:Angular Potential Partial Fractions}
\end{equation}
To analyze the behavior of the solution near the north pole $\theta = 0$ ($x \to 1$), we use the Frobenius ansatz $S(x) = (1-x)^\mu \sum_{p=0}^{\infty} A_{p}(1-x)^{p}$ and at leading order, \eqref{eq:Zeroth Order Angular Equation Explicit} leads to the indicial equation for $\mu$
\begin{equation}
	\mu^2 = \frac{1}{4}(m+\hat{s})^2 \implies \mu_\pm = \pm\frac{1}{2}|m+\hat{s}|\,.
	\label{eq:Indicial Equation North Pole}
\end{equation}
Requiring the solution to remain finite at the north pole rules out the negative root $\mu_-$ and selects the non-negative exponent:
\begin{equation}
	\mu = \frac{1}{2}|m+\hat{s}|\,.
	\label{eq:Indicial Exponent North Pole Value}
\end{equation}
Similarly, near the south pole $\theta = \pi$ ($x \to -1$), we use the Frobenius ansatz $S(x) = (1+x)^\zeta \sum_{p=0}^{\infty} B_{p}(1+x)^{p}$ and at leading order, \eqref{eq:Zeroth Order Angular Equation Explicit} leads to the indicial equation for $\zeta$
\begin{equation}
	\zeta^2 = \frac{1}{4}(m-\hat{s})^2 \implies   \zeta_\pm = \pm\frac{1}{2}|m-\hat{s}|\,,
	\label{eq:Indicial Equation South Pole}
\end{equation}
where the leading singular contribution in \eqref{eq:Zeroth Order Angular Equation Explicit} comes from the second term in \eqref{eq:Angular Potential Partial Fractions}. Imposing regularity at the south pole again selects the non-negative root:
\begin{equation}
	\zeta = \frac{1}{2}|m-\hat{s}|\,.
	\label{eq:Indicial Exponent South Pole Value}
\end{equation}

\subsubsection*{Eigenvalue of the zeroth-order angular equation}

To determine the eigenvalue $\lambda_0$, we factor out the singular behavior at $x = \pm 1$ by substituting the ansatz
\begin{equation}
S(x) = (1-x)^\mu (1+x)^\zeta w(x)\,,
\label{eq:Ansatz S regular}
\end{equation}
into the zeroth-order angular equation \labelcref{eq:Zeroth Order Angular Equation Explicit}. Using the relations $4\mu^2 = (m+\hat{s})^2$ and $4\zeta^2 = (m-\hat{s})^2$, the singular poles cancel, and $w(x)$ satisfies the Jacobi differential equation:
\begin{equation}
(1-x^2)\frac{d^2 w}{dx^2} + 2\left[\zeta - \mu - (\mu + \zeta + 1)x\right]\frac{dw}{dx} + \left[\lambda_0 + {s(s+1)+ \bar{s}^2} - (\mu + \zeta)(\mu + \zeta + 1)\right]w = 0\,.
\label{eq:Jacobi Differential Equation x}
\end{equation}
Regularity of $w(x)$ across the entire domain $x \in [-1, 1]$ requires the eigenvalue $\lambda_0$ to satisfy the quantization condition:
\begin{align}
	\lambda_0 + {s(s+1)+ \bar{s}^2} - (\mu + \zeta)(\mu + \zeta + 1) = k(k+2\mu+2\zeta+1)\,,
\end{align}
where $k$ is a nonnegative integer. Simplifying, we find
\begin{equation}
	\lambda_0 = (k + \mu + \zeta {-s})(k + \mu + \zeta {+s} + 1) { - \bar{s}^2}\,.
	\label{eq:Eigenvalue Condition Jacobi}
\end{equation}
To understand where this condition comes from, we have to revisit the behavior at the poles. We have already set $\mu$ and $\zeta$, in \eqref{eq:Indicial Exponent North Pole Value} and \eqref{eq:Indicial Exponent South Pole Value} respectively, to demand regularity at $x = \pm1$. However, we still need to ensure that $w(x)$ is also regular at the poles. To do so, we construct a power series solution around one of the poles. Choosing $x=1$, we have
\begin{equation}
	w(u) = \sum_{p=0}^\infty b_p u^p \,,
	\label{eq:Power Series w}
\end{equation}
where we have defined $u \equiv 1 - x \in [0,2]$. After the change of variables, \eqref{eq:Jacobi Differential Equation x} becomes
\begin{equation}
	u(2-u)\frac{d^2 w}{du^2} + 2\left[2\mu + 1 - (\mu + \zeta + 1)u\right]\frac{dw}{du} + \left[\lambda_0 {+ \bar{s}^2} - (\mu + \zeta { - s})(\mu + \zeta { + s} + 1)\right]w = 0\,.
	\label{eq:Jacobi Differential Equation u}
\end{equation}
Matching powers of $u^p$, we obtain the recurrence relation
\begin{equation}
	2(p+1)(p+2\mu+1)b_{p+1} = \left[(p + \mu + \zeta { - s} )(p + \mu + \zeta { + s} + 1) - \lambda_0 { - \bar{s}^2}\right]b_p \,.
	\label{eq:Recurrence Relation b}
\end{equation}
In the large-$p$ limit, the ratio of consecutive coefficients satisfies
\begin{equation}
	\lim_{p\to\infty}\frac{b_{p+1}}{b_p} = \frac{1}{2}\,.
	\label{eq:Large p limit}
\end{equation}
By the ratio test, the series has a radius of convergence of $2$, which places the south pole $x = -1$ (i.e., $u = 2$) directly on the boundary of convergence. For an arbitrary value of $\lambda_0$, the series does not terminate; as $u \to 2$, the infinite sum diverges as
\begin{equation}
	w(u) \underset{u\to 2}{\sim} (2-u)^{-2\zeta} = (1+x)^{-2\zeta}\,.
	\label{eq:Asymptotic Divergence w}
\end{equation}
Substituting this asymptotic behavior into \eqref{eq:Ansatz S regular}, the full solution near the south pole behaves as
\begin{equation}
	S(x) \underset{x\to -1}{\sim} (1+x)^\zeta (1+x)^{-2\zeta} = (1+x)^{-\zeta} = (1+x)^{-\frac{1}{2}|m-\hat{s}|}\,,
	\label{eq:Asymptotic Divergence S}
\end{equation}
which reintroduces the singular root $\zeta_-$ discarded in \eqref{eq:Indicial Exponent South Pole Value} and thus violates regularity at $x = -1$. The only way to avoid this divergence is for the power series \labelcref{eq:Power Series w} to terminate after a finite number of terms, reducing $w(u)$ to a polynomial that remains finite at $u = 2$. Because the recurrence relation \labelcref{eq:Recurrence Relation b} relates $b_{p+1}$ directly to $b_p$, if $b_{k+1} = 0$ for some non-negative integer $p = k$ (with $b_k \neq 0$), then all subsequent coefficients $b_{p > k}$ vanish identically, and the series truncates to a polynomial of degree $k \in \mathbb{Z}_{\ge 0}$. Setting the right-hand side of \eqref{eq:Recurrence Relation b} to zero for $p = k$ therefore gives the eigenvalue condition as given in \eqref{eq:Eigenvalue Condition Jacobi}.

\subsubsection*{The NUT charge and the effective angular momentum}

Let us now define the effective angular momentum parameter
\begin{equation}
\hat{l} \equiv k + \mu + \zeta\,,
\label{eq:Effective Angular Momentum Definition}
\end{equation}
in terms of which the zeroth-order eigenvalue takes the almost standard form
\begin{equation}
	\lambda_0 = (\hat{l}-s)(\hat{l}+s+1) {-\bar{s}^2} \,.
	\label{eq:Zeroth Order Eigenvalue Standard}
\end{equation}
Using the definitions of $\mu = \frac{1}{2}|m+\hat{s}|$ and $\zeta = \frac{1}{2}|m-\hat{s}|$, as given in \eqref{eq:Indicial Exponent North Pole Value} and \eqref{eq:Indicial Exponent South Pole Value} respectively, we obtain
\begin{equation}
\mu + \zeta = \frac{1}{2}|m+\hat{s}| + \frac{1}{2}|m-\hat{s}| = \max(|m|,|\hat{s}|)\,.
\label{eq:Sum Indicial Exponents}
\end{equation}
Thus, the parameter $\hat{l}$ is given by
\begin{equation}
\hat{l} = k + \max(|m|,|\hat{s}|)\,, \qquad k \in \{0,1,2,\dots\}\,,
\label{eq:Effective Angular Momentum Explicit}
\end{equation}
and the corresponding regular eigenfunctions are proportional to the Jacobi polynomials, $w(x) \propto P_k^{(2\mu,2\zeta)}(x)$.

In the static limit, $\hat{s} = s$ and $\hat{l}$ reduces to the standard integer harmonic number $l \equiv k + \max(|m|,|s|) \in \mathbb{Z}$.\footnote{This is  the condition satisfied by the usual multipole index $l\geq  \max(|m|,|s|)$.} On the other hand, for a small but finite frequency $\abs{\bar{s}} = 2 \abs{n\omega} \ll 1$, we can write\footnote{Starting from \eqref{eq:Effective Angular Momentum Explicit}, we express $k$ in terms of the unperturbed index $l$ as $k = l - \max(|m|,|s|)$.}
\begin{equation}
	\hat{l} = l + \max(|m|,|\hat{s}|) - \max(|m|,|s|)\,,
	\label{eq:Effective Angular Momentum Shift}
\end{equation}
where the NUT-induced shift depends on the relative magnitude of $|m|$ and $|s|$, which both take on integer values. In particular, we have the following cases:
\begin{itemize}
	\item $|m| > |s|$: Then $|m| \ge |s| + 1$ such that $\max(|m|,|s+\bar{s}|) = |m|$. Therefore, $\hat{l} = l$ and receives no linear correction in $n\omega$.
	\item $|m| < |s|$: Since $|s| \ge |m| + 1$, we have $\max(|m|,|s+\bar{s}|) = |s+\bar{s}| = |s| + \operatorname{sgn}(s)\bar{s}$. This induces a linear shift so that $\hat{l} = l + \operatorname{sgn}(s)\bar{s}$. Note that this is valid only for $s \neq 0$, otherwise $|m| < |s|$ is never satisfied.
	\item $|m| = |s|$: Since $|m|$ and $|s|$ are equal, the value of $\max(|m|,|\hat{s}|)$ depends on whether $\abs{\hat{s}} = \abs{s+\bar{s}}$ is larger or smaller than $\abs{s}$, which is determined by the relative sign of $s$ and $\bar{s}$.   Specifically, if $s$ and $\bar{s}$ have the same sign ($\operatorname{sgn}(s \bar{s}) > 0$), then $|\hat{s}| = |s| + |\bar{s}| > |m|$, which yields $\hat{l} = l + 2|n\omega|$. Conversely, if $s$ and $\bar{s}$ have opposite signs ($\operatorname{sgn}(s \bar{s}) < 0$), then $|\hat{s}| = |s| - |\bar{s}| < |m|$, so $\max(|m|,|\hat{s}|) = |m|$ and $\hat{l} = l$. In the special case that $s = m = 0$, $|\hat{s}| = |\bar{s}|$, which gives $\hat{l} = l + 2|n\omega|$.
\end{itemize}
This can be summarized neatly as
\begin{align} \label{eq:lhatcases}
	\hat{l} = \begin{cases} 
		l &  |m| > |s| \quad \text{or} \quad |m|=|s| \quad \text{and} \quad s\bar{s}<0\,, \\
		l + 2\operatorname{sgn}(s)n\omega & |m| < |s| \,, \\
		l+2|n\omega| & |m|=|s| \quad \text{and} \quad s\bar{s}\geq 0\,.
	\end{cases}
\end{align}

\subsubsection*{Adding the perturbation to the zeroth-order eigenvalue spectrum}

With the exact zeroth-order spectrum $\lambda_0 = { (\hat{l}-s)(\hat{l}+s+1)}{-\bar{s}^2}$ defined by \eqref{eq:Zeroth Order Eigenvalue Standard}, we now include the perturbation $L_1(x)$ given in \eqref{eq:Differential Operators L0 L1}. We denote the normalized zeroth-order eigenfunctions of \eqref{eq:Zeroth Order Angular Equation Explicit} by 
\begin{align}
	\ket{\hat{s}\hat{l}m} \nonumber &\equiv S_{\hat{l}m}^{(0)}(x) \\&{=\left(\frac{k! (2 \zeta +2 k+2 \mu +1) \Gamma (k+2 \zeta +2 \mu +1)}{2^{2 \zeta + 2 \mu + 1}\Gamma (k+2 \zeta +1) \Gamma (k+2 \mu +1)}\right)^{1/2}} (1-x)^\mu (1+x)^\zeta P_k^{(2\mu,2\zeta)}(x)\,,
\end{align}
which are orthonormal on $x \in [-1,1]$ such that
\begin{align}
	\int_{-1}^1 \dd x \, \abs{S_{\hat{l}m}^{(0)}(x)}^2 = 1\,.
\end{align}
Solving \eqref{eq:Angular Perturbation Equation Compact} order by order in $a\omega$ via standard perturbation theory yields the eigenvalues
\begin{equation}
    \begin{split}
        \lambda = { (\hat{l}-s)(\hat{l}+s+1) {-\bar{s}^2}} - \bra{\hat{s}\hat{l}m}L_1(x)\ket{\hat{s}\hat{l}m} + \sum_{\hat{l}'\neq \hat{l}} \frac{\abs{\bra{\hat{s}\hat{l}'m}L_1(x)\ket{\hat{s}\hat{l}m}}^2}{\hat{l}(\hat{l}+1)-\hat{l}'(\hat{l}'+1)} + \ldots\,,
    \end{split}
    \label{eq:Perturbation Series Lambda}
\end{equation}
where the matrix elements are defined as
\begin{equation}
    \bra{\hat{s}\hat{l}'m}L_1(x)\ket{\hat{s}\hat{l}m} \equiv \int_{-1}^{1} \dd x \,\, S_{\hat{l}'m}^{(0)*}(x) \, L_1(x) \, S_{\hat{l}m}^{(0)}(x)\,.
    \label{eq:Matrix Element Definition}
\end{equation}
Although the basis functions $S_{\hat{l}m}^{(0)}(x)$ are weighted Jacobi polynomials rather than standard spin-weighted spherical harmonics, since in general $\hat{s}, \hat{l} \notin \mathbb{Z}$, the recurrence and orthogonality relations of $P_k^{(2\mu,2\zeta)}(x)$ depend algebraically only on $\hat{l}$ and on the combinations $4\mu^2 = (m+\hat{s})^2$ and $4\zeta^2 = (m-\hat{s})^2$. Consequently, the integral \labelcref{eq:Matrix Element Definition} has the exact same functional form as the spin-weighted spherical harmonic integral appearing in the Kerr angular problem \cite{Press:1971wr, breuer:1977}, with $l$ and $s$ analytically continued to $\hat{l}$ and $\hat{s}$:\footnote{Because the recurrence relations of Jacobi polynomials are rational functions of their parameters, they hold for arbitrary real values, whether integer or non-integer. For integer arguments, these overlap integrals reduce to products of Clebsch-Gordan coefficients, which evaluate to specific rational functions of $(l,s,m)$. Their analytic continuation to non-integers $(\hat{l},\hat{s})$ is therefore identical to the Jacobi polynomial overlap integrals. Thus, expressing the integrals in Clebsch-Gordan notation serves merely as a compact shorthand for these rational expressions, without assuming integer angular momentum representations.}
\begin{equation} \label{eq:Integrals_Kerr_Angular_Problem}
    \begin{split}
        \bra{\hat{s}\hat{l}'m}L_1(x)\ket{\hat{s}\hat{l}m} = a^2\omega^2\lrb{\frac{1}{3}\delta_{\hat{l}'\hat{l}} + \frac{2}{3}\lrp{\frac{2\hat{l}+1}{2\hat{l}'+1}}^\frac{1}{2}\braket{\hat{l}2m0}{\hat{l}'m}\braket{\hat{l}2(-\hat{s})0}{\hat{l}'(-\hat{s})}} \\  - 2 a\omega (\hat{s}-2\bar{s})\lrb{\lrp{\frac{2\hat{l}+1}{2\hat{l}'+1}}^{\frac{1}{2}}\braket{\hat{l}1m0}{\hat{l}'m}\braket{\hat{l}1(-\hat{s})0}{\hat{l}'(-\hat{s})}} + ({ 2ma\omega - a^2\omega^2}) \delta_{\hat{l}'\hat{l}} \,\,,
    \end{split}
\end{equation}
where $\braket{l_1 l_2 m_1 m_2}{l_3 m_3}$ denotes the Clebsch-Gordan coefficients analytically continued in their arguments and the last two terms contribute trivially to the integral in \eqref{eq:Integrals_Kerr_Angular_Problem} since they are $x$-independent. The eigenvalue can then be obtained directly from the Kerr expression by replacing $l \rightarrow \hat{l}$, $s \rightarrow \hat{s}$, and $2 a \omega s \rightarrow 2 a \omega (\hat{s} - 2 \bar{s})$, which is valid up to $\mathcal{O}\left((a\omega)^2,(n\omega)^2\right)$. This gives
\begin{equation}
    \begin{split}
        \lambda & = { (\hat{l}-s)(\hat{l}+s+1) {-\bar{s}^2}} - 2 a\omega\frac{m\hat{s}\lrp{\hat{s}-2\bar{s}}}{\hat{l}(\hat{l}+1)} \\ & - a^2 \omega^2 \lrb{A_0(\hat{l})-\frac{2(\hat{s}-2\bar{s})^2}{\hat{l}}B_{-1}(\hat{l})^2 + \frac{2(\hat{s}-2\bar{s})^2}{\hat{l}+1}B_{1}(\hat{l})^2} { - 2ma\omega + a^2\omega^2}\,,
    \end{split}
    \label{eq:Eigenvalue Expansion E}
\end{equation}
where
\begin{equation}
    \begin{split}
        A_0(\hat{l}) & = \frac{1}{3} + \frac{2}{3} \frac{\left[3m^2 - \hat{l}(\hat{l}+1)\right]\left[3\hat{s}^2 - \hat{l}(\hat{l}+1)\right]}{(2\hat{l} - 1)\hat{l}(\hat{l}+1)(2\hat{l}+3)}\,, \\
        B_{-1}(\hat{l}) & = \left[ \frac{(\hat{l}^2 - m^2)(\hat{l}^2 - \hat{s}^2)}{\hat{l}^2 (4\hat{l}^2 - 1)} \right]^{\frac{1}{2}}\,, \\
        B_1(\hat{l}) & = \left[ \frac{(\hat{l} - m + 1)(\hat{l} + m + 1)(\hat{l} - \hat{s} + 1)(\hat{l} + \hat{s} + 1)}{(2\hat{l} + 1)(2\hat{l} + 3)(\hat{l} + 1)^2} \right]^{\frac{1}{2}}\,.
        \label{eq:Eigenvalue Expansion E Coefficients}
    \end{split}
\end{equation}
Substituting the expression for $\hat{l}$ in \eqref{eq:Effective Angular Momentum Shift},  $\hat{s} = s + \bar{s}$ in \eqref{eq:Effective Spin and Azimuthal Parameters} and \labelcref{eq:Eigenvalue Expansion E Coefficients} into the eigenvalue expansion \labelcref{eq:Eigenvalue Expansion E} yields the general separation constant valid for all harmonic numbers up to second order in $a\omega$ and $n\omega$:
\begin{align}
	\lambda &= l(l+1)-s(s+1) - 2 a \omega \lrp{m+\frac{m s^2}{l(l+1)}}  +{ 2 \sigma (2l+1)n\omega} \nonumber \\
	& \qquad { + 4(\sigma^2-1)n^2\omega^2 + 4 \sigma (a \omega)(n\omega)\,\frac{m s^2 (2l+1)}{l^2(l+1)^2}} + a^2\omega^2\left(H(l+1)-H(l)\right) \nonumber \\
	& \qquad + \order{a\omega (n^2\omega^2),n\omega(a^2\omega^2),(a\omega)^3,(n\omega)^3}\,,
	\label{eq:Angular Eigenvalues Teukolsky KTN}
\end{align}
where
\begin{align}
    H(l)  &= \frac{2(l^2-m^2)(l^2-s^2)^2}{(2l-1)l^3(2l+1)}\,.
    \label{eq:Definition H Function}
\end{align}
The first line of \eqref{eq:Angular Eigenvalues Teukolsky KTN} are the terms linear in the expansion while the second line are the terms at quadratic order. We have introduced the constant $\sigma=\{0,\pm 1\}$, whose specific value depends on $m$ and $s$, as described in \eqref{eq:lhatcases}. Specifically:
{
\begin{align} \label{eq:sigmacases}
	\sigma = \begin{cases} 
		0 &  |m| > |s| \quad \text{or} \quad |m|=|s| \quad \text{and} \quad s\bar{s}<0\,, \\
		\operatorname{sgn}(s) & |m| < |s| \,, \\
		\operatorname{sgn}(\bar{s}) & |m|=|s| \quad \text{and} \quad s\bar{s}\geq 0\,.
	\end{cases}
\end{align}}
Note that for $|m| < |s|$, the NUT charge only appears at first order, as $\sigma^2=1$, and there is a linear contribution $2\operatorname{sgn}(s)(2l+1)n\omega$ as well as a mixed $\mathcal{O}(a\omega\,n\omega)$ correction.

In principle, this procedure can be extended to arbitrary order in $a\omega$ and $n\omega$ to obtain higher-order corrections to the eigenvalues.

\subsection{Analytical solutions to the radial equation} \label{subsection:Analytical solutions to the radial equation}

Following the MST method \cite{Mano:1996gn,Mano:1996mf,Mano:1996vt,Sasaki:2003xr}, the solutions to the Kerr-Taub-NUT radial Teukolsky equation \eqref{eq:Teukolsky Radial Equation Kerr-NUT} can be expressed as series of hypergeometric functions. Below, we demonstrate how this is achieved, reviewing the original MST construction in the process. We begin by noting that \labelcref{eq:Teukolsky Radial Equation Kerr-NUT} can be cast in a form closely analogous to that of Kerr geometry
\begin{equation}
	\Delta R'' + 2(r-M)(s+1)R'+\lrb{\frac{K^2 - 2is(r-M)K}{\Delta} + 4is\omega r - \lambda}R = 0\,,
	\label{eq:Teukolsky Radial Equation Basic Form}
\end{equation}
where $\Delta$ is defined in \eqref{eq:Metric Functions Kerr-NUT} and
\begin{equation}
	K = \omega(r^2 + a^2 + n^2 - 2anC) - am \,.
\end{equation}
We will continue setting the parameter $C = 0$, as discussed in Section~\ref{sec:KTN metric}. The presence of the terms $(a^2 - n^2)$ in $\Delta$ and $(a^2 + n^2)$ in $K$, which appear with opposite signs, prevents us from simply generalizing the Kerr results by replacing $a^2$ with a suitable combination of $a^2$ and $n^2$, either a sum or a difference. Therefore, we need to show that \eqref{eq:Teukolsky Radial Equation Basic Form} can be rewritten in a form resembling the hypergeometric differential equation, enabling it to be solved using the MST formalism. To this end, we define the following quantities
\begin{equation}
	\begin{split}
		\epsilon = 2M\omega\,,  \quad \xi &  = \frac{n}{M}\,, \quad q = \sqrt{\chi^2-\xi^2}\,, \quad \kappa = \sqrt{1-q^2}\,, \quad \tau = \frac{\epsilon(1+\xi^2)-m \chi}{\kappa}\,,
	\end{split}
	\label{eq:Parameters Teukolsky Radial Equation}
\end{equation}
together with the dimensionless spin parameter $\chi = a/M$. Note that $\xi$ is the dimensionless NUT charge. After the change of variables $y = \omega r$, with $y_{\pm} = \omega r_{\pm}$, along with the definitions \labelcref{eq:Parameters Teukolsky Radial Equation}, the radial equation \labelcref{eq:Teukolsky Radial Equation Basic Form} transforms into
\begin{align}
\nonumber		& \dv[2]{R}{y} + (s+1)\lrp{\frac{1}{y-y_+} + \frac{1}{y-y_-}}\dv{R}{y} 
		+ \left[1 + \frac{1}{y-y_+}\lrp{\epsilon +is + \frac{\epsilon +2is}{\kappa}}
		\right. \\
		\nonumber &\left. + \frac{1}{y-y_-}\lrp{\epsilon + is - \frac{\epsilon +2is}{\kappa}} + \frac{1}{(y-y_+)^2}\frac{\lrp{\epsilon -is +\tau}^2+s^2}{4} + \frac{1}{(y-y_-)^2}\frac{\lrp{\epsilon -is - \tau}^2+s^2}{4}\right. \\ 
		 & \left. + \frac{1}{(y-y_+)(y-y_-)}\lrp{-\lambda + \frac{\epsilon^2}{2} - \frac{\tau^2}{2} - is\epsilon + \epsilon \kappa \tau - \epsilon^2}\right]R = 0\,.
		\label{eq:Teukolsky Radial Equation Variable Y}
\end{align}
The radial equation \labelcref{eq:Teukolsky Radial Equation Variable Y}, as written above, has the same structure as its Kerr counterpart (see eq.~(B.1) in \cite{Mano:1996vt}), differing only in the definitions of the parameters $q$, $\xi$, $\kappa$, and $\tau$. This means the MST method carries over directly, and we briefly review its construction below \cite{Mano:1996vt,Mano:1996gn,Sasaki:2003xr}.

There are two independent solutions of \eqref{eq:Teukolsky Radial Equation Variable Y}, that can each be expressed as a series of hypergeometric functions. The first solution, denoted $R_{\text{in}}$ for ingoing solution, is written as a series of \textit{regular} hypergeometric functions ${}_2 F_1 (a,b;c;z)$, and is convergent for all $r$ except $r = \pm\infty$; the second solution, called $R_C$ for Coulomb solution, is written as a series of \textit{confluent} hypergeometric functions ${}_1 F_1 (a;b;z)$, and is convergent in the region $r_+ < r \leq \infty$. A solution valid over the entire range of the $r$ coordinate can be constructed by matching both solutions $R_{\text{in}}$ and $R_{C}$, yielding a result that can be expressed in the basis of $R_{C}$ functions.

To obtain the solutions $R_{\text{in}}$ and $R_{C}$ of \eqref{eq:Teukolsky Radial Equation Variable Y}, we recast the radial equation once more so that it takes the form of the hypergeometric differential equation. The first solution $R_{\text{in}}$ is obtained by performing an additional change of variables
\begin{equation}
	y - y_+ = -\epsilon  \kappa z \,,
	\label{eq:Definition Variable X}
\end{equation}
such that
\begin{equation}
	R_\text{in}(z) = (-z)^\alpha(1-z)^\beta e^{i\epsilon\kappa z}\, U_{\text{in}}(z)\,,
	\label{eq:Transformation R Regular Hypergeometric Solution}
\end{equation}
where $\alpha$ and $\beta$ are chosen so that $R_\text{in}(z)$ satisfies  ingoing boundary conditions
\begin{equation}
	\alpha = \frac{1}{2}\lrb{-s - i(\epsilon -is + \tau)}\,, \qquad \beta = \frac{1}{2}\lrb{-s + i(\epsilon -is - \tau)}\,.
	\label{eq:Definitions of Alpha and Beta}
\end{equation}
The transformations \eqref{eq:Definition Variable X}, \eqref{eq:Transformation R Regular Hypergeometric Solution} and \eqref{eq:Definitions of Alpha and Beta} applied to \eqref{eq:Teukolsky Radial Equation Variable Y} yield an equation for $U_{\text{in}}(z)$ given by
\begin{equation} 
	\begin{split}
		& z(1-z)\,U''^\nu_{\text{in}}(z) + \lrb{1 - s -i\epsilon -i\tau - (2-2i\tau)z}\,U'^\nu_{\text{in}}(z) + \lrp{\nu + i\tau}\lrp{\nu + 1 -i\tau}\,U^\nu_{\text{in}}(z) \\ &  = 2i\epsilon \kappa\lrb{-z(1-z)\,U'^\nu_{\text{in}}(z) + \lrp{1-s+i\epsilon-i\tau}z\,U^\nu_{\text{in}}(z)} \\ & + \lrb{-\lambda - s(s+1) + \nu(\nu+1) + \epsilon^2 - i\epsilon \kappa (1-2s)}\,U^\nu_{\text{in}}(z)\,,
		\label{eq:Teukolsky Radial Equation Variable U}
	\end{split}
\end{equation}
where the subscript denotes that the solution will satisfy ingoing boundary conditions. Here we introduce the complex parameter $\nu$, which is the renormalized angular momentum \cite{Mano:1996vt} and serves as a labeling parameter from now on. Importantly, $\nu$ can be written as a perturbative expansion in $\epsilon$ and provides a convenient way to analytically continue the solution. We will compute its explicit value in Section~\ref{subsec:Low-frequency expansion of the solutions}.

We have written \eqref{eq:Teukolsky Radial Equation Variable U} in a particular way so that the left-hand side takes the form of the hypergeometric equation, while the right-hand side appears as a perturbation of that equation. This makes it clear why the full solution naturally arises as a series of hypergeometric functions. Imposing the following ansatz
\begin{align} \label{eq:Uinexpansion}
	U^{\nu}_{\mathrm{in}}(z) = \sum_{j=-\infty}^{\infty} a^{\nu}_{j} \, {}_2 F_{1} 
	\left(j + \nu + 1 - i\tau, - j - \nu - i\tau ; 1 - s - i\epsilon - i\tau ; z 
	\right)\,,
\end{align}
leads to a purely algebraic recursion relation for the coefficients $a_{j}^{\nu}$ given by
\begin{equation}
	\alpha_j^\nu a_{j+1}^\nu + \beta_{j}^\nu a_{j}^\nu + \gamma_{j}^\nu a_{j-1}^\nu = 0\,,
	\label{eq:Recurrence Relation Coefficients}
\end{equation}
where
\begin{align}
	\alpha_j^\nu &= \frac{i\epsilon \kappa(j+\nu +1+s+i\epsilon)(j+\nu+1+s-i\epsilon)(j+\nu+1+i\tau)}{(j+\nu+1)(2j+2\nu+3)}\,,
	\\
	\beta_{j}^\nu &= - \lambda -s(s+1)+(j+\nu)(j+\nu+1)+\epsilon^2 + \epsilon \kappa \tau + \frac{\epsilon \kappa \tau(s^2+\epsilon^2)}{(j+\nu)(j+\nu+1)}\,,
	\\
	\gamma_j^\nu &=-\frac{i\epsilon \kappa (j+\nu-s+i\epsilon)(j+\nu-s-i\epsilon)(j+\nu-i\tau)}{(j+\nu)(2j+2\nu-1)}\,.
\end{align}
The angular eigenvalues $\lambda$ defined in \eqref{eq:Angular Eigenvalues Teukolsky KTN} enter the recurrence relation \labelcref{eq:Recurrence Relation Coefficients} through the coefficients $\beta_{j}^{\nu}$. The coefficients of the recursion relation possess the symmetry $\alpha^{\nu}_{j}=\gamma^{-\nu-1}_{-j}$ and $\alpha^{-\nu-1}_{-j}=\gamma^{\nu}_{j}$ as well as $\beta^{\nu}_{j}=\beta^{-\nu-1}_{-j}$. As a result, $a^{\nu}_{j}$ satisfies the same recursion relation as $a^{-\nu-1}_{-j}$ so both $\nu$ and $(-\nu-1)$ satisfy the recursion relation. Then, one may write the ingoing solution as two separate terms with this convenient labeling
\begin{equation}
	R_{\mathrm{in}} = R_0^{\nu} + R_{0}^{-\nu-1}\,,
	\label{eq:Radial Ingoing Solution R0}
\end{equation}
where
\begin{align}
\nonumber		R_0^{\nu} & = e^{i\epsilon \kappa z} (-z)^{\nu - s - \frac{i}{2} (\epsilon - \tau)} (1-z)^{\frac{i}{2}(\epsilon - \tau)} \sum_{j=-\infty}^{\infty} \bigg( a_j^\nu \frac{\Gamma(1-s-i\epsilon-i\tau) \Gamma(2j + 2\nu+1)}{\Gamma(j+\nu+1-i\tau)\Gamma(j+\nu+1-s-i\epsilon)} \\ & \times(-z)^j {}_2 F_1(-j-\nu-i\tau, -j-\nu+s+i\epsilon; -2j-2\nu;z^{-1}) \bigg)\,,
	\label{eq:Radial Regular Solution}
\end{align}
and $\nu$ and $a^{\nu}_{j}$ are solved order-by-order in the frequency expansion via the recursion relation \eqref{eq:Recurrence Relation Coefficients}.

The second independent solution to \eqref{eq:Teukolsky Radial Equation Variable Y} is expressed as a series of confluent hypergeometric functions. In this case we define the variable
\begin{align}
	\tilde{z} = \omega(r - r_{-})\,,
    \label{eq:Tilde z Coordinate}
\end{align}
and write
\begin{equation}
	R_{C} = \tilde{z}^{-1-s}\lrp{1-\frac{\epsilon \kappa}{\tilde{z}}}^{-s-\frac{i}{2}(\epsilon+\tau)}f_{\nu}(\tilde{z})\,,
\end{equation}
where  $f_\nu$ satisfies the following differential equation
\begin{align}
		&\tilde{z}^2 f_\nu'' + \lrb{\tilde{z}^2 + 2(\epsilon + is)\tilde{z} - \nu(\nu+1)}f_\nu 
		= \epsilon \kappa \tilde{z}(f_\nu'' + f_\nu) + \epsilon \kappa (s-1+i\epsilon+i\tau)f_\nu' \\ 
\nonumber		& \quad - \frac{\epsilon \kappa \lrp{1-i\tau}(s-1+i\epsilon)}{\tilde{z}}f_\nu + \lrb{\lambda + s(s+1) - \nu(\nu+1) -\epsilon^2 - \epsilon \kappa \tau + \epsilon \kappa (\epsilon + is)}f_\nu\,.
\end{align}
Analogous to \eqref{eq:Teukolsky Radial Equation Variable U}, we solve this equation order by order using a series expansion. This time, however, we expand in terms of confluent hypergeometric functions rather than ordinary hypergeometric functions. The solution can also be written as two terms with the labeling of $\nu$ and $(-\nu-1)$ such that
\begin{align}
	R_{C} = R_{C}^{\nu} + R_{C}^{-\nu-1}\,,
\end{align}
where
\begin{equation}
	\begin{split}
		R_{C}^\nu & = 2^\nu e^{-i\tilde{z}} \lrp{1-\frac{\epsilon \kappa}{\tilde{z}}}^{-s-\frac{i}{2}(\epsilon + \tau)} \tilde{z}^{\nu-s} \sum_{j=-\infty}^\infty (-2i\tilde{z})^j  a_j^\nu \\ & \times \frac{\Gamma(j+\nu+1+s-i\epsilon)\Gamma(\nu+1-s+i\epsilon)}{\Gamma(\nu+1+s-i\epsilon)\Gamma(2j+2\nu+2)} {}_1 F_1 (j+\nu+1-s+i\epsilon,2j+2\nu+2,2i\tilde{z})\,.
		\label{eq:Radial Coulomb Solution}
	\end{split}
\end{equation}
We now have constructed $R_{\mathrm{in}}$ in \labelcref{eq:Radial Regular Solution} and $R_{C}$ in \labelcref{eq:Radial Coulomb Solution} that solve the radial Teukolsky equation \eqref{eq:Teukolsky Radial Equation Kerr-NUT}. Before proceeding to compute the response function ${}_s \mathcal{F}_{lm}(\omega)$, our solution must satisfy two conditions:
First, it must obey ingoing boundary conditions, and second, it must be valid over the range of positive values of the $r$ coordinate such that the asymptotic behavior at large $r$ can be extracted as $r \rightarrow \infty$. Notably, the ingoing radial solution \labelcref{eq:Radial Regular Solution} can be written in the Coulomb basis after matching it with the Coulomb solution \labelcref{eq:Radial Coulomb Solution} in the large overlapping region where both are convergent, $r_{+} < r < \infty$. This feature was noted in \cite{Perry:2024vwz} in the context of extremal Kerr black holes and was used to extract the response function from the matched radial solution, given by
\begin{equation}
	R = K_{\nu} R_{C}^\nu + K_{-\nu-1} R_{C}^{-\nu-1}.
	\label{eq:Radial Ingoing Solution Coulomb Basis}
\end{equation}
The matching between the two bases of solutions determines the coefficient $K_{\nu}$ \cite{Mano:1996gn} and is given by
\begin{align}
\label{eq:Knu Coefficient}		& K_\nu = \frac{(2 \epsilon \kappa)^{-\nu + s} 2^{-s} \Gamma(1 - s - i\epsilon - i\tau) \Gamma(2\nu + 1) \Gamma(2\nu + 2)}{\Gamma(\nu + 1 - i\tau) \Gamma(\nu + 1 - s - i\epsilon) \Gamma(\nu + 1 - s + i\epsilon)} 
		\\ \nonumber	 & \times  \left(\sum_{j=0}^{\infty} \frac{(2\nu + 1)_j \, (\nu + 1 + s - i\epsilon)_j a^{\nu}_j(s)}{j! \, (\nu + 1 - s + i\epsilon)_j} \right)^* 
	\left( \sum_{j=-\infty}^{0} \frac{(-1)^j \, (\nu + 1 + s - i\epsilon)_j a^{\nu}_j(s)}{(- j)! \, (2\nu + 2)_j \, (\nu + 1 - s + i\epsilon)_j}\right)^{-1}\,.
\end{align}
Note that $\lrp{a}_{j}$ denotes the Pochhammer symbol $\lrp{a}_{j}
= \frac{\Gamma(a+j)}{\Gamma(a)}$. The coefficient $K_{-\nu-1}$ is obtained by replacing $\nu\rightarrow -\nu-1$.

Previous work using MST to compute the response function of Kerr, such as in \cite{Charalambous:2021mea}, employed the ingoing solution \labelcref{eq:Radial Regular Solution}. In principle, this solution is not valid as $r \to \infty$, but this does not affect the response function as it is extracted by extending the near-zone expansion of \labelcref{eq:Radial Regular Solution} to the intermediate zone, as we show in Section \ref{subsec:thedifferentregions}. Nevertheless, we will instead follow the approach of \cite{Perry:2024vwz}, which uses the solution valid for all values of $r$, including at infinity, i.e., the matched solution \labelcref{eq:Radial Ingoing Solution Coulomb Basis}.

%%%%%%%%%%%%%%%%%%%%%%%%%%%%%%%%%%%%%%%%%%%%%%%%%%%%%%%%%%%%%%%%%
%%%%%%%%%%%%%%%%%%%%%%%%%%%%%%%%%%%%%%%%%%%%%%%%%%%%%%%%%%%%%%%%%
\section{Dynamical Love numbers} \label{sec:dynamicalLovenumbers}
%%%%%%%%%%%%%%%%%%%%%%%%%%%%%%%%%%%%%%%%%%%%%%%%%%%%%%%%%%%%%%%%%
%%%%%%%%%%%%%%%%%%%%%%%%%%%%%%%%%%%%%%%%%%%%%%%%%%%%%%%%%%%%%%%%%

In this section, we compute the dynamical Love numbers for the Kerr-Taub-NUT black hole using the solutions to the perturbation equations obtained above, and extract the non-ambiguous, scheme-independent terms of these Love numbers. For such terms previously obtained in the literature, we provide a detailed matching with these existing findings; other results are new to this work.

\subsection{The different regions} \label{subsec:thedifferentregions}

The solution \eqref{eq:Radial Ingoing Solution Coulomb Basis} is valid for the entire range of $r$, from the horizon out to (and including) infinity. Yet, to compute the tidal response within black hole perturbation theory, it is useful to distinguish the form of the solution between distinct regions in the spacetime and perform a matched asymptotic expansion, see e.g. \cite{Rodriguez:2026iot,Chakraborty:2026qru}. These regions satisfy the following conditions:
\begin{itemize}
    \item In the \emph{near-zone} region, the typical wavelength $\overline{\lambda}$ of the emitted radiation is larger than the characteristic size of the source $d$; i.e. $d=2M$ for a Schwarzschild black hole; $d=r_{+}$ as defined in \eqref{eq:horizonvalues} in the case of Kerr-Taub-NUT. Consequently, $\overline{\lambda} \gg r_{+}$, and the near zone is defined by $r_{+}\leq r \ll \overline{\lambda}$. The relation $\overline{\lambda} = 1/\omega$ (in natural units) yields the condition on the frequency $r_{+}\leq r \ll 1/\omega$, which naturally leads to $\omega r\ll 1$ or $\tilde{z}\ll 1$ using the definition \eqref{eq:Tilde z Coordinate}.
    
    It is within this region that an analytical expression can be consistently obtained, order by order in $\epsilon = 2 M \omega$, for the low-frequency ($M\omega \ll 1$) expansion of the ingoing radial function given by the MST solution \eqref{eq:Radial Ingoing Solution Coulomb Basis}. Note that a naive attempt to expand the ingoing radial function at low frequencies, without applying the near-zone approximation ($\tilde{z}\ll 1$), leads to derivatives with respect to the first argument of the hypergeometric $_{1}F_{1}$ functions in \eqref{eq:Radial Coulomb Solution}, which significantly complicates the analytical computation, as discussed in \cite{Casals:2026cko}.
    Therefore, our approach consists of a two-step procedure: expanding the ingoing solution for $\tilde{z}\ll 1$ followed by an additional expansion imposing $M\omega \ll 1$.
    \item The \emph{far-zone} region is defined as the area distant from the black hole, i.e., $r\gg r_{+}$, extending to spatial infinity. In terms of the $\tilde{z}$ coordinate, the far-zone condition can be expressed as $\tilde{z}\gg \omega (r_{+} -r_{-})$. Within this region, wave propagation and retardation effects, such as tail effects, must be taken into account. Note that the ingoing MST solution in the Coulomb basis converges even at $r=\infty$ \cite{Sasaki:2003xr}.
    \item The \emph{buffer zone} (or \emph{intermediate zone}) is defined as the region where the near-zone and far-zone radial solutions overlap. It is within this region that the matched asymptotic expansion is performed to identify the tidal response. Thus, in this region, our expansion must satisfy the three conditions above simultaneously: the near-zone condition $\tilde{z}\ll1$, the far-zone condition $r\gg r_{+}$, and the low-frequency limit $M\omega \ll 1$. These conditions are satisfied under the requirement $\omega (r_{+}-r_{-}) \ll \tilde{z} \ll 1$.
\end{itemize}
In Section \ref{subsec:Low-frequency expansion of the solutions}, we will study the solution \eqref{eq:Radial Ingoing Solution Coulomb Basis} in the near-zone by performing the appropriate expansions ($\tilde{z}\ll 1$ and $\epsilon \ll 1$). We then extend the solution into the intermediate zone which will allow us to read off the response function. Before proceeding, however, in Section \ref{sec:AmbiguitiesResponseFunction}, we discuss the subtleties and ambiguities in defining the tidal response function.

\subsection{Ambiguities in the tidal response function} \label{sec:AmbiguitiesResponseFunction}
As mentioned in the introduction, the tidal response functions of an object are essentially Wilson coefficients of an EFT approach to a point-particle in an external field. These Wilson coefficients affect, for example, the emitted gravitational waves of the system and so are observable. In the EFT, the response function is a property of the object and thus must be calculated from the ``microscopic'' theory governing this object. This is precisely what black hole perturbation theory gives us --- a way to calculate the actual response functions of a black hole.

However, to understand how the response function calculated in black hole perturbation theory is then translated or encoded in the EFT Wilson coefficients, one must in principle carefully match the microscopic calculation in black hole perturbation theory to an EFT calculation. This has been done previously, mostly in the context of the Schwarzschild black hole \cite{Ivanov:2022hlo,Caron-Huot:2025tlq,Kobayashi2025,Combaluzier--Szteinsznaider:2025eoc}, with fewer studies for Kerr black holes \cite{Saketh:2023bul, Chakraborty:2026dox}.

In this section, we highlight the ambiguities and subtleties that arise on the black hole perturbation side of this calculation. In the process, we will formulate a procedure in Section \ref{subsec:extractinpractice} to identify which coefficients can be unambiguously extracted and how to extract them in practice.

\subsubsection{Analytic continuation to non-integers}\label{sec:analyticcontinuation}

As emphasized in Section~\ref{subsec:thedifferentregions}, the method of extracting the tidal response function ${}_{s}\mathcal{F}_{lm}$ boils down to expanding the regular solution \eqref{eq:Radial Ingoing Solution Coulomb Basis} in the intermediate zone, which then admits an asymptotic expansion in powers of $1/r$. We can then identify a source $\mathcal{O}\left(r^\nu\right)$ and response $\mathcal{O}\left(r^{-\nu-1}\right)$ with the solution taking the general form
\begin{equation}\label{eq:Phigeneralexpansion}
	R \sim \left(\frac{r}{r_0}\right)^{\nu}\left(c_0 + \cdots \right) + \left(\frac{r}{r_0}\right)^{-\nu-1}\left(d_0 + \cdots \right)\,,
\end{equation}
where we write $\sim$ so we can forget about an overall normalization of the full solution, and the $\cdots$ stand for other terms in the $1/r$ expansion which do not feature in our discussion; $r_0$ is a characteristic length scale of the solution, typically given by $r_0\sim M$. We denote the coefficient of each term in the subleading expansions with a labeling corresponding to the power of $1/r$. The coefficients $c_0$ and $d_0$ are the leading terms and in general depend on $\nu$ and $\epsilon$.

As is known for the MST approach \cite{Charalambous:2021mea,Ivanov:2022hlo,Saketh:2023bul,Kobayashi2025}, for non-integer $\nu$, the leading-order term in the response, $(r/r_0)^{-\nu-1}d_0$, does not mix with the subleading terms in the expansion of the source. To extract the response, we factor out the source leading term, so that the first term is unity and we replace $\nu$ in the exponent via
\begin{align} \label{eq:nutolplusdelta}
	\nu = l + \delta\,,
\end{align}
where $l$ is an integer and $\delta$ is perturbatively small and independent from $\epsilon$. Then
\begin{align} \label{eq:Rexpandedgen1}
	R \sim \left(\frac{r}{r_0}\right)^{\nu}\left[\left(1 + \cdots \right) + \left(\frac{r}{r_0}\right)^{-2l-1}\left(\frac{r}{r_0}\right)^{-2\delta} \left(\frac{d_{0}}{c_0}+ \cdots \right) \right]\,.
\end{align}
We can define our ``bare'' response function ${}_{s}\mathcal{F}_{lm}$ as
\begin{align} \label{eq:bareresponsenotexpanded}
	{}_{s}\mathcal{F}_{lm} = \left(\frac{r}{r_0}\right)^{-2\delta} \frac{d_0}{c_0}\,.
\end{align}
Since we will be calculating the response order-by-order in the frequency expansion via the recursion relations \eqref{eq:Recurrence Relation Coefficients}, we must also demand that the zero-frequency limit is well-defined. This means that the $\nu\rightarrow l$ limit, for integer $l$, must also be well-defined. However, the bare response function \eqref{eq:bareresponsenotexpanded} diverges in the limit $\nu\rightarrow l$. This divergence is not physical; the entire function $R$ in \eqref{eq:Phigeneralexpansion} is in fact regular. To make this explicit, we note that there is a subleading term in the first $\cdots$ in \eqref{eq:Rexpandedgen1} that leads to
\begin{align}
	R \sim \left(\frac{r}{r_0}\right)^{\nu}\left[1 + \cdots + \left(\frac{r}{r_0}\right)^{-2l-1}\left(\frac{c_{2l+1}}{c_0}  + \left(\frac{r}{r_0}\right)^{-2\delta} \frac{d_0}{c_0}\right) + \cdots \right]\,,
\end{align}
where $c_0, d_0$ and $c_{2l+1}$ are functions of $\nu$ and therefore must also be expanded after imposing \eqref{eq:nutolplusdelta} giving us
\begin{equation}
	\frac{d_0}{c_0} = \frac{\eta_{-1}}{\delta} + \eta_0 + \eta_{1}\delta + \eta_2\delta^2+ \mathcal{O}(\delta^3)\,, \qquad \frac{c_{2l+1}}{c_0} = \frac{\tilde\eta_{-1}}{\delta} + \tilde\eta_0 + \tilde\eta_{1} \delta + \tilde\eta_2\delta^2 +\mathcal{O}(\delta^3)\,,
\end{equation}
and $\eta_{i}$ and $\tilde\eta_{i}$ are the coefficients in the expansion. In general, the poles $\eta_{-1}$ and $\tilde\eta_{-1}$ do not vanish; regularity of the full solution $R$ implies $\eta_{-1}+\tilde\eta_{-1}=0$, which can be shown explicitly using 
\eqref{eq:Radial Ingoing Solution Coulomb Basis}. Even though the full solution \eqref{eq:Phigeneralexpansion} is regular as $\nu\rightarrow l$, the bare response function \eqref{eq:bareresponsenotexpanded} is not; expanding ${}_{s}\mathcal{F}_{lm}$ in $\delta$ gives
\begin{align} \label{eq:bareresponse}
	{}_{s}\mathcal{F}_{lm}
	&= \frac{\eta_{-1}}{\delta} + \left[\eta_0 - 2\eta_{-1}\log(r/r_0)\right]
	+ \left[\eta_{1}-2\eta_0\log(r/r_0) + 2\eta_{-1}\log^2(r/r_0)\right]\delta \\
	\nonumber & + \left[\eta_2-2\eta_1\log(r/r_0)+ 2\eta_{0}\log^2(r/r_0) -\frac43\eta_{-1}\log^3(r/r_0)\right]\delta^2 + \mathcal{O}(\delta^3)\,.
\end{align}
To obtain a sensible and well-defined result for the tidal response function, a subtraction of the pole contribution is necessary. It has by now been well-documented that this subtraction is entirely analogous to the renormalization that must happen in the EFT. One can choose, for example, minimal subtraction: simply subtracting $\eta_{-1}/\delta$ from ${}_{s}\mathcal{F}_{lm}$. However, since different schemes can differ by finite counterterms, the resulting finite part of the response function --- here, $\eta_0$ --- becomes scheme-dependent; this can only be resolved by performing an explicit match of the asymptotic expansion with an analogous EFT expansion. However, the leading-order logarithmic term clearly remains scheme-independent, as it is unaffected by the renormalization scheme. In other words, in the presence of a pole, i.e. when $\eta_{-1}\neq 0$, then the finite part with coefficient $\eta_0$ of the response function is ambiguous, but the logarithmic running whose coefficient is proportional to $\eta_{-1}$ remains unambiguous. On the other hand, if $\eta_{-1}=0$, then the finite response $\eta_0$ is well-defined and unambiguous.

Note that this entire discussion is a consequence of the analytic continuation in $l$ to non-integer values: the source and response can only be separated unambiguously for non-integer $\nu=l+\delta$; while the full solution is smooth as $\delta\to0$, the source and response separately are not.

\subsubsection{The low-frequency expansion}
Our solutions are ultimately a low-frequency expansion in $\epsilon$, meaning that all coefficients $\eta_{i}$ and $\tilde{\eta}_{i}$ will also have an expansion in $\epsilon$. For example,
\begin{align}\label{eq:etacoefepsexpansion} \eta_{-1} = \eta_{-1}^{(0)} + \eta_{-1}^{(1)}\epsilon + \eta_{-1}^{(2)}\epsilon^2 + \cdots\,, \qquad \eta_{0} = \eta_{0}^{(0)} + \eta_{0}^{(1)}\epsilon + \eta_{0}^{(2)}\epsilon^2 + \cdots\,.
\end{align}
The above statements about poles in $\delta$ then continue to hold order by order in the expansion for $\epsilon$. 
For example, if $\eta_{-1}^{(i)}=0$, the (bare) response function at this order ${}_{s}\mathcal{F}_{lm}^{(i)} = \eta_0^{(i)}\epsilon^i$ is scheme-independent; if $\eta_{-1}\neq 0$, then we have ${}_{s}\mathcal{F}_{lm}^{(i)} = -2\eta_{-1}^{(i)}\epsilon^i\log (r/r_0) + \text{(finite)}$, where the finite part is ambiguous (i.e. scheme-dependent) at this order.

Note that  the low-frequency $\epsilon$ expansion is different than the ``analytic continuation expansion'' in $\delta = \nu-l$ discussed above. This distinction may seem artificial as ultimately we must set $\delta$ to its explicit value as a function of $\epsilon$: $\delta =\delta(\epsilon)$, as given in \eqref{eq:Renormalized Angular Momentum} in the low-frequency expansion. However, it is absolutely crucial to separate the two limits, $\delta\rightarrow 0$ and $\epsilon\rightarrow 0$, because they have different physical origins. In particular, we \emph{first} subtract the $1/\delta$ divergences, and then we perform the $\epsilon$-expansion of the response function --- and it is only in this last step that we evaluate $\delta$ on the particular value $\delta=\delta(\epsilon)$.

\subsubsection{Coordinate transformations, scale matching, and EFT renormalizations}
There are a few other ambiguities that we must be careful of when attempting to extract the unambiguous parts of the tidal response coefficients.

\paragraph{Choice of radial coordinate.} A smooth change of radial coordinate that preserves its leading behavior, $r\to r+\alpha_0+\alpha_1/r+\cdots$, can reshuffle terms within the subleading terms of the series in \eqref{eq:Phigeneralexpansion}. For non-integer $\nu$, it therefore leaves $d_0/c_0$ unchanged, which contains both the constant and the logarithmic parts of the bare response \eqref{eq:bareresponse}. For integer $l$, it would instead move subleading terms of the source into the coefficient of $r^{-l-1}$; this is precisely the mixing discussed above. A rescaling $r\to\alpha r$, on the other hand, would change the response function; this rescaling is equivalent to changing the scale of the logarithm.

\paragraph{Scale of the logarithm.} The logarithmic running term $\log (r/r_0)$ in a response function contains an intrinsic scale $r_0$ which makes the logarithm dimensionless.\footnote{In Section~\ref{subsec:Low-frequency expansion of the solutions} we use $r_0=2M\kappa=(r_+-r_-)$.} Writing the response at a given order $\epsilon^i$ as ${}_{s}\mathcal{F}_{lm}^{(i)} = k^{(i)}+\beta^{(i)}\log(r/r_0)+\mathcal{B}^{(i)}\log^2(r/r_0)$, a rescaling $r_0\to\alpha r_0$ gives
\begin{align}
	k^{(i)}\to k^{(i)}+\beta^{(i)}\log\alpha+\mathcal{B}^{(i)}\log^2\alpha \,, \quad \beta^{(i)}\to\beta^{(i)}+2\mathcal{B}^{(i)}\log\alpha \,, \quad  \mathcal{B}^{(i)} \to \mathcal{B}^{(i)} \,.
\end{align}
In this way, only the highest power of the logarithm at a given order is independent of $r_0$; in particular, the constant term $k^{(i)}$ is only unambiguous at orders where no logarithmic running is present.

\paragraph{Matching to the EFT.} To relate the tidal response function calculated in black hole perturbation theory to the Wilson coefficients of the EFT, the two respective asymptotic expansions need to be matched. Matching the subleading terms in this $1/r$ expansion can lead to a renormalization of the relation between the response function from the black hole perturbation theory and the one obtained from the EFT,\footnote{This is closely related to the freedom of choosing the radial coordinate: e.g.\ an \emph{$\epsilon$-dependent rescaling} $r\to(1+c_1\epsilon+\cdots)r$ changes the response function by a factor of this form and shifts the scale of the logarithm by an $\epsilon$-dependent amount.} i.e.
\be \label{eq:EFTrescalingambiguity} \left({}_{s}\mathcal{F}_{lm}\right)_{\text{BHPT}} = \left({}_{s}\mathcal{F}_{lm}\right)_{\text{EFT}}\left(1 + n_1 \epsilon + n_2 \epsilon^2 + \cdots\right)\,,\ee
where the $n_i$ coefficients can only be calculated by comparing the calculations between the two methods. We refer the reader to \cite{Kobayashi2025} for more details. The ambiguity \eqref{eq:EFTrescalingambiguity} entails that \emph{only leading order in $\epsilon$ terms in the response function are unambiguous} for every functional form (constant, $\log$, $\log^2$, \ldots) that appears in the response.

\paragraph{Example: Schwarzschild.} For Schwarzschild, as is well known, the first non-zero constant tidal response coefficient appears at $\mathcal{O}(\epsilon)$, so this coefficient can be unambiguously extracted from black hole perturbation theory; the constant terms at $\mathcal{O}(\epsilon^2)$ and higher are ambiguous due to \eqref{eq:EFTrescalingambiguity}. They also depend on $r_0$, as there is a logarithm at these orders. The leading-order $\log$ term is $\mathcal{O}(\epsilon^2)$ --- this is again unambiguous, but further $\log$ terms at $\mathcal{O}(\epsilon^3)$ and higher are ambiguous. The first, and therefore unambiguous, $\log^2$ term appears at $\mathcal{O}(\epsilon^4)$ and so on.

\subsubsection{Extracting unambiguous tidal responses}\label{subsec:extractinpractice}
In practice, to extract the response function, we proceed as follows:
\begin{itemize}
	\item We start with the general expansion \eqref{eq:Phigeneralexpansion} of the radial solution. We factor out the leading term of the source so that the first term is unity while we substitute \eqref{eq:nutolplusdelta} for $\nu$ in the exponent of the decaying terms to get the solution to be of the form \eqref{eq:Rexpandedgen1}.
	
	\item The bare response function ${}_{s}\mathcal{F}_{lm}$ can be read off as in \eqref{eq:bareresponsenotexpanded}, which can be then expanded for small $\delta$ by replacing $\nu$ via \eqref{eq:nutolplusdelta}.
	
	\item In this way, $1/\delta$ poles will appear and we can read off the coefficients $\eta_{-1}$ and $\eta_0$ from the $1/\delta$ poles and the finite $\delta^0$ pieces of this expression, respectively.
	\item With a minimal subtraction scheme, we can subtract off the diverging poles and only then can we substitute $\delta = \delta(\epsilon)$, i.e. replace $\delta$ by its own functional form of $\epsilon$ (see below in \eqref{eq:Renormalized Angular Momentum}) and expand for small $\epsilon$.
\end{itemize}

Ultimately, due to the ambiguities discussed above, the unambiguous terms we can extract in this fashion are those that (a) are \emph{leading order} in $\epsilon$ for a given functional form (e.g. finite, $\log$, $\log^2$, ...); and moreover (b) at a given order in $\epsilon$, the finite piece is only unambiguous if the logarithmic term is zero. For example, as we will see below, the response function for Kerr has a leading-order logarithmic term $\mathcal{O}(\epsilon)$, meaning we can extract this leading order logarithmic term as well as the finite $\mathcal{O}(\epsilon^0)$ term (i.e. the static response) unambiguously. For Schwarzschild, the leading-order $\mathcal{O}(\epsilon^0)$ response vanishes completely and the leading order logarithmic term is $\mathcal{O}(\epsilon^2)$, so also the $\mathcal{O}(\epsilon)$ constant piece can be extracted unambiguously.

Since ultimately we replace $\delta=\delta(\epsilon)$ where $\delta(\epsilon)\sim\epsilon$ or $\delta(\epsilon)\sim\epsilon^2$, terms in the $\delta$-expansion will mix with terms in the $\epsilon$-expansion. For example, if, say, $\eta_{-1}\sim \mathcal{O}(\epsilon^2)$ and $\delta\sim\epsilon^2$, then from \eqref{eq:bareresponse} the \emph{leading order} $\log$ term would ultimately be:
\begin{align}
	\left.{}_{s}\mathcal{F}_{lm}\right|_{\text{leading log}} = -2\left(\eta_{-1}^{(2)}\epsilon^2 + \eta_0^{(0)}\delta\right)\log \left(\frac{r}{r_0}\right)\,.
\end{align}
Finally, from \eqref{eq:bareresponse}, it is clear that there is always a tower of logarithmic powers $(\log r/r_0)^n \delta^{n-1}$ terms coming from the $(r/r_0)^{-2\delta}$ exponential. For Schwarzschild, where $\delta\sim \epsilon^2$ and $\eta_{-1}\sim \epsilon^2$, this leads to a $\epsilon^4(\log r/r_0)^2$ term \cite{Solon:2026ubm}. For Kerr-Taub-NUT, in the case where $\delta\sim \epsilon$, we have $\eta_{-1}\sim \epsilon$ and so the log-squared term enters at $\sim \epsilon^2(\log r/r_0)^2$ as we show in \eqref{eq:KTNquadLog2} below. In general, we can rewrite the leading $\log^n$ part of \eqref{eq:bareresponse} as:
\begin{align}
	\left.{}_{s}\mathcal{F}_{lm}\right|_{\text{leading log$^n$}} = \beta|_{\rm lead}\left(\log(r/r_0) - \delta \log^2 (r/r_0) + \cdots \right) = \beta|_{\rm lead}\frac{1-e^{-2\delta \log(r/r_0)}}{2\delta}\,,
\end{align}
so that it is clear that the whole tower of leading-order log powers is entirely fixed by the leading-order $\log$ coefficient $\beta|_{\rm lead}$.\footnote{This was noticed for Schwarzschild in \cite{Solon:2026ubm}.} In particular, the leading-order $\log^2$ term is always given by:
\begin{align}\label{eq:leadingcalB}
	\mathcal{B}|_{\rm lead} = -(\delta\beta)|_{\rm lead}\,,
\end{align}
where we use the notation $\mathcal{F} = k + \beta \log (r/r_0) + \mathcal{B} \log^2  (r/r_0)$ for the response function (see also below in \eqref{eq:responsedefinition} and \eqref{eq:responsedefinition2}).

\subsection{Low-frequency expansion of the solutions} \label{subsec:Low-frequency expansion of the solutions}

\paragraph{A note on the near-zone expansion and the hypergeometric function}
Consider the $\tilde{z}$- and $\nu$-dependent part of the radial solution \eqref{eq:Radial Ingoing Solution Coulomb Basis}:
\begin{equation}
	\begin{split}
		R_{C}^\nu \sim \tilde{z}^{\nu} \sum_{j=-\infty}^\infty (-2i\tilde{z})^j  a_j^\nu \times P(j,\nu,\epsilon)\times {}_1 F_1 (a,b,2i\tilde{z})\,.
		\label{eq:RadialCoulombWithoutPrefactor}
	\end{split}
\end{equation}
In our approach, we first perform a near-zone expansion ($\tilde{z}\ll1$) of the radial function \eqref{eq:RadialCoulombWithoutPrefactor}. As discussed above in Section \ref{subsec:thedifferentregions}, this is necessary to construct an analytical, order-by-order expansion in $\epsilon$ of the MST solution in the small-frequency limit while avoiding derivatives of hypergeometric functions, which are difficult to compute analytically. Note further that the coefficients $K_\nu$ and $K_{-\nu-1}$ are unaffected by this expansion, as they do not depend on $z$.

In general, the hypergeometric functions appearing in the radial functions can be expanded as
\begin{equation}
	{}_1F_1\left(a,b,2i\tilde{z}\right) = c_0 + c_1 \tilde{z} + c_2 \tilde{z}^2 + \mathcal{O}\left(\tilde{z}^3\right)\,,
\end{equation}
with particular coefficients $c_i$ that depend on $a$ and $b$. The order to which the hypergeometric functions are expanded directly affects the final $\mathcal{O}(\tilde{z}^0)$ term of the full near-horizon expansion of \eqref{eq:RadialCoulombWithoutPrefactor}. This can be seen, for example, by considering the $j=-1$ term. Expanding the hypergeometric function only up to $\mathcal{O}(\tilde{z}^0)$, with ${}_1F_1=c_0$ yields $R\sim\tilde{z}^\nu (-2 i\tilde{z})^{-1}a_{-1}^\nu P(-1,\nu,\epsilon)c_0$, which is clearly $\order{\tilde{z}^{-1}}$. However, if one considers the expansion of the hypergeometric function up to $\mathcal{O}(z)$, i.e., ${}_1F_1=c_0 + c_1 \tilde{z}$, the product of $c_1 \tilde{z}$ and $1/\tilde{z}$ yields an $\mathcal{O}(\tilde{z}^0)$ contribution, thereby also contributing to the $\mathcal{O}(\tilde{z}^0)$ part of the radial solution.

This can occur for every $j\neq 0$, so in principle there are an infinite number of $\mathcal{O}(\tilde{z}^0)$ terms arising from higher-order contributions for all possible values of $j$. Nevertheless, these higher-order contributions can be neglected. Indeed, after performing the near-zone expansion of both the $\nu$ and $(-\nu-1)$ solutions, we express the radial functions as a power series in $\epsilon$. There, we find that the $\mathcal{O}(\tilde{z}^0)$ terms that came from the higher-order contributions are indeed higher-order \emph{in the $\epsilon$ expansion} than the order we are interested in, and thus can be neglected.

\paragraph{The low-frequency expansion}
		
Both the coefficients in the expansion $a^{\nu}_{j}$ and the renormalized angular momentum $\nu$ admit an expansion in $\epsilon$ which we determine using the recursive relation \eqref{eq:Recurrence Relation Coefficients}. However, as discussed in Section~\ref{sec:AmbiguitiesResponseFunction}, we assume that $\nu$ is treated as independent from $\epsilon$ until the end of the calculation to ensure proper analytic continuation of $l$ to non-integers. This allows us to extract the poles and avoid the subtle issues of mixing of orders in $\epsilon$ in the response function. For this reason, we solve $a_{j}^{\nu}$ perturbatively in $\epsilon$ while keeping $\nu$ fixed. To do so, we normalize the $j=0$ term so that $a_0^\nu = a_0^{-\nu-1} = 1$ and then solve the recursive relation for $j\neq 0$, which fixes the coefficients $a_{j}^{\nu}$. To $\mathcal{O}(\epsilon^2)$, we find
\begin{subequations} \label{eq:acoeffs}
	\begin{align}
		 a_1^\nu &= -\frac{i \epsilon  (\nu -s+1)^2 (\kappa  \nu +\kappa +i m \chi )}{(\nu +1) (2 \nu +1) (l-\nu -1) (l+\nu +2)} + \frac{i \epsilon^2 (2 l+1) \xi  \sigma  (\nu -s+1)^2 (\kappa  \nu +\kappa +i m \chi )}{(\nu +1) (2 \nu +1) (-l+\nu +1)^2 (l+\nu +2)^2}
		\\& \nonumber + \frac{\epsilon ^2 (\nu -s+1)^2 \left(-l (l+1) (\nu +1) (\nu +2) \left(1+\xi^2\right)-m^2 s^2 \chi ^2+i \kappa  m (\nu +1) s^2 \chi \right)}{l (l+1) (\nu +1)^2 (\nu +2) (2 \nu +1) (l-\nu -1) (l+\nu +2)}\,,
		\\
		a_{-1}^\nu &= \frac{\epsilon  (\nu +s)^2 (m \chi +i \kappa  \nu )}{\nu  (2 \nu +1) \left(l^2+l-\nu ^2+\nu \right)} -\frac{\epsilon^2(2 l+1) \xi  \sigma  (\nu +s)^2 (m \chi +i \kappa  \nu )}{\nu  (2 \nu +1) \left(l^2+l-\nu ^2+\nu \right)^2}
		\\& \nonumber -\frac{\epsilon ^2 (\nu +s)^2 \left(l (l+1) (\nu -1) \nu  \left(1+\xi^2\right)+ms^2 \chi( m \chi + i \kappa \nu)\right)}{l (l+1) (\nu -1) \nu ^2 (2 \nu +1) (l-\nu +1) (l+\nu )}\,,
		\\
		a_2^\nu &= -\frac{\epsilon ^2 (\nu -s+1)^2 (\nu -s+2)^2 (\kappa  \nu +\kappa +i m \chi ) (\kappa  (\nu +2)+i m \chi )}{(\nu +1) (\nu +2) (2 \nu +1) (2 \nu +3) (l-\nu -2) (l-\nu -1) (l+\nu +2) (l+\nu +3)}\,,
		\\
		a_{-2}^\nu &= -\frac{\epsilon ^2 (\nu +s-1)^2 (\nu +s)^2 (\kappa  (\nu -1)-i m \chi ) (\kappa  \nu -i m \chi )}{(\nu -1) \nu  (2 \nu -1) (2 \nu +1) (l-\nu +1) (l-\nu +2) (l+\nu -1) (l+\nu )}\,.
	\end{align}
\end{subequations}

In general, at a given order in the frequency expansion, the coefficients $a^{\nu}_{j}$ depend on the parameters $\chi$ and $\xi$ of the black hole, as well as the spin of the field $s$ and the harmonic numbers $(l,m)$.
Note that the coefficients in general behave as $a_{j}^\nu \sim \order{\epsilon^\abs{j}}$ and therefore only the $j = \{-2,-1,0,1,2\}$ coefficients up to quadratic order in $\epsilon$ are relevant. We note our expressions for the coefficients match those of \cite{Casals:2026cko} in the limiting case when the NUT charge is zero and $s=-2$.\footnote{See equation (5.1) of \cite{Casals:2026cko}.}

The relation between $\nu$ and $l$ is fixed by the $j=0$ case. Up to $\mathcal{O}(\epsilon^2)$, we find that the renormalized angular momentum $\nu$ must be given by
\begin{equation}
	\begin{split}
		\nu &= l + \epsilon \Delta l_1 + \epsilon^2 \Delta l_2\,, \\
		\Delta l_1 &= \sigma \xi\,, \\
		\Delta l_2 &=  \frac{1 + \xi^2}{2l+1} \left[ -2 - \frac{s^2}{l(l+1)} + \frac{((l+1)^2 - s^2)^2}{(2l+1)(2l+2)(2l+3)}\right. \left.- \frac{(l^2 - s^2)^2}{(2l-1)2l(2l+1)} \right]\,.
	\end{split}
	\label{eq:Renormalized Angular Momentum}
\end{equation}
At $\mathcal{O}(\epsilon^2)$, $\Delta l_2$ depends only on the harmonic number $l$ and spin $s$ of the perturbation field, as well as the NUT charge $\xi$ of the background. The dependence on the NUT charge in $\Delta l_2$ is quite simple and appears in the overall factor of $(1+\xi^2)$, whereas for $a_{j}^{\nu}$ the NUT charge appears both in $(1+\xi^2)$ and implicitly in $\kappa$.\footnote{While it might be expected that the response function for Kerr-Taub-NUT can be a simple shift from that of Kerr by taking $\kappa_{\mathrm{Kerr}}\to \kappa_{\mathrm{KTN}}$, the factor $(1+\xi^2)$ in $\nu$ and $a^{\nu}_{j}$ obstructs this naive generalization.}
The coefficient $\Delta l_1$ in \eqref{eq:Renormalized Angular Momentum} depends on the azimuthal number $m$ through $\sigma$ as given in \eqref{eq:sigmacases}. The parameter $\nu$ will also start depending on $\chi$ and explicitly on $m$ from $\mathcal{O}(\epsilon^3)$, see e.g. \cite{Casals:2016soq}. For Schwarzschild, the next nonzero term in the expansion for $\nu$ is at $\mathcal{O}(\epsilon^4)$.

Finally, note that although our results are written for generic values of $j,s$ and $l$, there are special values of these integers that may need to be considered separately. For example, the zeroth-order in the epsilon expansion of $(j+\nu)$, $(j+\nu+1)$ and $(2j+2\nu-1)$ may vanish. In these cases, the denominator of some of the terms in the recursion relation \eqref{eq:Recurrence Relation Coefficients} gives divergences in $\epsilon$. Therefore, the scaling $a_{j}=\mathcal{O}(\epsilon^{|j|})$ may fail for particular values of $j,s$ and $l$.  A careful analysis of this subtlety can be found in \cite{Casals:2015nja}, where it was shown that the above expansions are valid as long as $\mathrm{min}(l+1,2l-1)>N$ where $N$ is the order of the frequency expansion. Therefore, the expansions we provide are valid for all values of $l$ up to $\mathcal{O}(\epsilon^2)$, except for the special cases $(s,l)=(0,0)$ and $(s,l)=(0,1)$; we will not consider these special cases separately here.\footnote{However, note also that it was shown that the expansions are surprisingly valid for $(s,l)=(0,1)$ and $(s,l)=(1,1)$, although $(s,l)=(0,0)$ must still be treated separately \cite{Casals:2015nja}.}

\medskip

We can now proceed with the expansion of the radial Coulomb function $R_{C}^{\nu}$ \eqref{eq:Radial Coulomb Solution} in the appropriate limits. Following the discussion in Section~\ref{subsec:thedifferentregions}, we first consider the near-zone limit ($\epsilon\ll 1$ and $\tilde{z}\ll 1$), where we find
\begin{equation}
	\begin{split}
		\eval{R_C^\nu}_{\substack{\tilde{z} \ll 1, \epsilon \ll 1}} &\propto 2^{\nu}e^{-i\tilde{z}}{\tilde{z}}^{\nu-s}\left(1-\frac{\epsilon\kappa}{\tilde{z}}\right)^{-s-\frac{i}{2}\lrp{\epsilon + \tau}}\lrp{P_0^\nu + \frac{P_{-1}^{\nu}}{\tilde{z}}+\ldots}\,.
	\end{split}
	\label{eq:Expansion Coulomb Solutions MW and WR}
\end{equation}
We note that only the $-2\leq j \leq 0$ terms in the summation in \eqref{eq:Radial Coulomb Solution} contribute to the expansion written above. For clarity, we only show the expansion of $R_C^\nu$; the $R_C^{-\nu-1}$ solution is obtained by taking $\nu \to - \nu - 1$. Both the $R_C^\nu$ and $R_C^{-\nu-1}$ solutions share an overall factor that is independent of $\nu$ and so it will not play a role in the final response function. The relevant term in the tidal response computation is given by the coefficient $P_0^{\nu}$:
	\begin{align}
			P_{0}^\nu & =
            \frac{\Gamma (1-s+\nu )}{\Gamma (2+2 \nu )} \Bigg[1 + \epsilon \left(\frac{(1+2 \nu ) (s-\nu ) \tilde{a}_{-1}^{\nu}}{s+\nu} +i  \psi^{(0)}(1-s+\nu ) \right)
			\nonumber \\& \label{eq:Coefficient RC Expansion} + \epsilon ^2 \Bigg(\frac{(s-\nu ) (1+s-\nu ) \nu  (1+2 \nu ) \tilde{a}_{-2}^{\nu}}{(-1+s+\nu ) (s+\nu )}-\frac{2 i \nu  (1+2 \nu ) \tilde{a}_{-1}^{\nu}}{(s+\nu)^2}
			 \\&  +\frac{i (s-\nu ) (1+2 \nu ) \tilde{a}_{-1}^{\nu} \psi ^{(0)}(1-s+\nu )}{s+\nu }-\frac{1}{2} \psi ^{(0)}(1-s+\nu
			)^2-\frac{1}{2} \psi ^{(1)}(1-s+\nu )
			\Bigg)
			+\order{\epsilon^3}\Bigg],
		\nonumber
	\end{align}
	and $P_{0}^{-\nu-1}$ is again given by the simple replacement $\nu\rightarrow -\nu-1$. The coefficients $\tilde{a}_{j}^\nu$ are defined as 
    \begin{align} \label{eq:arescaled}
        \tilde{a}_{j}^\nu = \frac{a_{j}^\nu}{\epsilon^{\abs{j}}}\,,
    \end{align}
    with $a_{j}^\nu$ given in \eqref{eq:acoeffs}. Finally, the small-frequency expansion of the coefficients $K_{\nu}$ can also be computed and, to second order, take the form
		\begin{align}
		\overline{K}_{\nu} &= J_0 \Bigg\{1+\epsilon  \left(J_{1} + k^{1}_{\nu} - \left(k^{1}_{-\nu-1}\right)^{*} \right) \nonumber
		\\&
		\qquad \qquad \qquad + \epsilon^2 \left(J_{2} + \left(J_1+ k^{1}_{\nu}\right)\left(k^{1}_{\nu} - \left(k^{1}_{-\nu-1}\right)^{*}\right) + k^{2}_{\nu} - \left(k^{2}_{-\nu-1}\right)^{*} \right)\Bigg\}\,,
	\end{align}
	where we have defined\footnote{For $m=0$, the terms $J_i$ become singular for $s\geq1$. However, the tidal response is unaffected as only the ratio $\overline{K}_{-\nu-1}/\overline{K}_{\nu}$ enters in the final result.}
	\begin{align} \label{eq:KtoKbar}
		K_{\nu} \equiv (2 \epsilon \kappa)^{-\nu + s} 2^{-s}  \overline{K}_{\nu}\,,
	\end{align}
	and
	\begin{align}
		k^{1}_{\nu} &= -\tilde{a}_{-1}^{\nu}(1+2 \nu )\frac{s-\nu}{s+\nu}\,,
		\\
		k^{2}_{\nu} &= (1+2 \nu )\frac{s-\nu}{s+\nu } \left(\tilde{a}_{-2}^{\nu}\frac{\nu  (-1-s+\nu ) }{-1+s+\nu }+\tilde{a}_{-1}^{\nu} \frac{2 i \nu }{s^2-\nu^2}\right)\,,
		\\
		J_0 &= \frac{\Gamma (1-s+2 i m \gamma ) \Gamma (1+2 \nu ) \Gamma (2+2 \nu )}{\Gamma (1-s+\nu )^2 \Gamma (1+2 i m \gamma +\nu )}\,,
		\\
		J_1 &= -\frac{i \left(\left(1+\kappa +\xi ^2\right) \psi ^{(0)}(1-s+2 i m \gamma )-\left(1+\xi ^2\right)
				\psi ^{(0)}(1+2 i m \gamma +\nu )\right)}{\kappa } \,,
		\\
		J_2 &= \frac{J_1^2}{2}-\frac{\left(1+\kappa +\xi ^2\right)^2 \psi^{(1)}(1-s+2 i m \gamma )-\left(1+\xi ^2\right)^2 \psi ^{(1)}(1+2 i m \gamma +\nu )}{2 \kappa ^2}\nonumber\\& +\psi ^{(1)}(1-s+\nu )\,,
	\end{align}
and
\begin{align}
    \gamma \equiv \frac{a}{r_+-r_-}\,.
\end{align}
We now can extend this solution to the intermediate zone by considering $\epsilon\kappa \ll\tilde{z}\ll 1$. This effectively eliminates the $P_{i}^{\nu}$ terms with $i<0$, as they are subleading in $1/\tilde{z}$, leaving only the $P_{0}^{\nu}$ term. By substituting the explicit expansions into \eqref{eq:Radial Ingoing Solution Coulomb Basis}, we find\footnote{As discussed previously for \eqref{eq:Expansion Coulomb Solutions MW and WR}, there is an overall factor that does not contribute to the tidal response function and thus we do not write it in \eqref{eq:Ingoing Solution Large R Limit}.}
\begin{equation}
	\begin{split} \eval{R}_{\epsilon\kappa \ll\tilde{z}\ll 1} \propto \,r^{-s}\Bigg[\lrp{\frac{r}{2M\kappa}}^{\nu}\lrp{P_{0}^{\nu} \overline{K}_{\nu} +\cdots} + \lrp{\frac{r}{2M\kappa}}^{-\nu-1} \lrp{P_{0}^{-\nu-1} \overline{K}_{-\nu-1} +\cdots}\Bigg]\,,
	\label{eq:Ingoing Solution Large R Limit}
	\end{split}
\end{equation}
where we have rewritten $\tilde{z}$ in terms of the radial coordinate $r$ and used \eqref{eq:KtoKbar}. The dots represent terms that are at least of $\mathcal{O}(r^{-1})$.

\medskip

So far, in accordance with our discussion in Section \ref{sec:AmbiguitiesResponseFunction}, we have kept $\nu$ unevaluated rather than substituting its explicit value from \eqref{eq:Renormalized Angular Momentum}. Using $\delta=\nu-l$, we can rewrite \eqref{eq:Ingoing Solution Large R Limit} as\footnote{Comparing to \eqref{eq:Rexpandedgen1}, we would need to set the parameter $r_0=2M\kappa$. However, we have slightly rearranged to include factors of $\kappa$ in the response, which effectively corresponds to a rescaling inside the argument of the logarithm. This does not affect the unambiguous parts of the response. Moreover, this factor of $\kappa^{2l+1}$ is an important part of the response, since it leads to a well-defined extremal limit for Kerr, as we show in \eqref{eq:extremalKerrresponse}.}
\begin{equation}
    R \sim \lrp{\frac{r}{2M\kappa}}^{\nu}\left(1 + \cdots +  \left(\frac{r}{2M}\right)^{-2l-1}\left(\frac{r}{2M\kappa}\right)^{-2\delta}\left[\kappa^{2l+1}\frac{P_{0}^{-\nu-1} \overline{K}_{-\nu-1}}{P_{0}^{\nu} \overline{K}_{\nu}}\right]\right)\,.
	\label{eq:Ingoing Solution Large R Limit 2}
\end{equation}
Comparing to \eqref{eq:Rexpandedgen1} and \eqref{eq:bareresponsenotexpanded}, the bare response function is
\begin{align} \nonumber
{}_s\mathcal{F}_{lm} &= \lrp{\frac{r}{2M\kappa}}^{-2\delta}\kappa^{2l+1}\left[\frac{P_{0}^{-\nu-1} \overline{K}_{-\nu-1}}{P_{0}^{\nu} \overline{K}_{\nu}}\right]\\ \label{eq:Fregularized}
&= \lrp{1-2\delta\log\left(\frac{r}{2M\kappa}\right) + \mathcal{O}(\delta^2)}\kappa^{2l+1}\left[\frac{P_{0}^{-\nu-1} \overline{K}_{-\nu-1}}{P_{0}^{\nu} \overline{K}_{\nu}}\right].
\end{align}
Ultimately, to calculate the response function, we expand \eqref{eq:Fregularized} to second order in $\delta$, by imposing \eqref{eq:nutolplusdelta} and \eqref{eq:acoeffs} in the square brackets and expanding for small $\delta$. Poles will appear of the form $1/\delta$, which we can remove via a minimal subtraction scheme.\footnote{We can impose \eqref{eq:acoeffs} later and it does not affect the structure of the diverging $1/\delta$ terms.} Imposing the $\epsilon$-dependent value of $\delta$ extracted  from \eqref{eq:Renormalized Angular Momentum}, we can obtain the finite response function in an expansion in $\epsilon$, which takes the general form
\begin{align} \label{eq:responsedefinition}
	{}_s\mathcal{F}_{lm} &\equiv {}_s\mathcal{F}_{lm}^{(0)} + \epsilon {}_s\mathcal{F}_{lm}^{(1)} + \epsilon^2 {}_s\mathcal{F}_{lm}^{(2)} +\mathcal{O}(\epsilon^3)\,,\\
\label{eq:responsedefinition2}	 {}_s\mathcal{F}_{lm}^{(i)} &= {}_sk^{(i)}_{lm} + {}_s\beta^{(i)}_{lm} \log \left(\frac{r}{2M\kappa}\right) + {}_s\mathcal{B}^{(i)}_{lm} \log^2 \left(\frac{r}{2M\kappa}\right)\,.
\end{align}
The constant ${}_sk_{lm}^{(i)}$ contains both the conservative (real) and dissipative (imaginary) parts of the tidal response while ${}_s\beta_{lm}^{(i)}$ is the coefficient of the logarithmic term and can be associated to running of the Love numbers.

In Section~\ref{subsection:RunningFromLove}, we make the expansion \eqref{eq:responsedefinition} fully explicit, present the results for the response function for Kerr-Taub-NUT and make comments about various limiting cases. In principle, as discussed above in Section \ref{sec:analyticcontinuation}, the way the $1/\delta$ poles have been subtracted in \eqref{eq:responsedefinition} from the bare response function \eqref{eq:Fregularized} introduces ambiguities due to renormalization-scheme dependence in the final result. We only report below on the terms that we are able to fully unambiguously extract, i.e. which are not dependent on the renormalization scheme used. We refer the reader to the discussion in Section \ref{sec:AmbiguitiesResponseFunction}, and especially Section \ref{subsec:extractinpractice}, for further details.

\subsection{The tidal response} \label{subsection:RunningFromLove}

The general result for the tidal response function given in \eqref{eq:responsedefinition} is obtained from \eqref{eq:Fregularized} upon renormalization and a perturbative expansion in $\epsilon$. Here, we present the resulting expressions for the first few orders in the frequency expansion of Kerr-Taub-NUT black holes, computed for general spin and harmonic numbers. We will comment on which terms are scheme-independent, including also several special, limiting cases of interest. This includes axisymmetric perturbations as well as the Schwarzschild and Taub-NUT solutions. Throughout, we compare our results to previous literature when available. Note that our results are also summarized in Section \ref{sec:Summary}.

%%%%%%%%%%%%%%%%%%%%%%%%%%%%%%%%%%%%%
%%%%%%%%%%%%%%%%%%%%%%%%%%%%%%%%%%%%%
\subsubsection*{Kerr-Taub-NUT}
%%%%%%%%%%%%%%%%%%%%%%%%%%%%%%%%%%%%%
%%%%%%%%%%%%%%%%%%%%%%%%%%%%%%%%%%%%%

There are three types of contributions to the response function, as shown in \eqref{eq:responsedefinition2}, and we will present our results for each order in the frequency expansion. In the static limit, the logarithmic terms vanish and we are left with
\begin{subequations}
	\begin{align}
		\label{eq:KTNstaticnonLog}
		{}_s k_{lm}^{\mathrm{KTN},(0)} &= \frac{(-1)^{l+s+1} \kappa^{2l+1}(l-s)! (l+s)! \Gamma \left(l+1+2im \gamma\right)}{2(2 l)!(2l+1)! \Gamma \left(2im\gamma-l\right)}\,,
		\\ \label{eq:KTNstaticLog1}
		{}_s\beta^{\mathrm{KTN},(0)}_{lm} &= 0\,,
		\\ \label{eq:KTNstaticLog2}
		{}_s\mathcal{B}^{\mathrm{KTN},(0)}_{lm} &= 0\,.
	\end{align}
\end{subequations}
In the limit that the NUT charge vanishes, the response we have derived reproduces the well-known result \cite{LeTiec:2020bos,LeTiec:2020spy}. Since there are no logarithmic contributions, ${}_s k_{lm}^{\mathrm{KTN},(0)}$ is scheme-independent. To make clear that ${}_s k_{lm}^{\mathrm{KTN},(0)}$ is purely dissipative, we use identities of the Gamma functions, including
\begin{equation}
	\begin{split}
		\left|\Gamma(l+1+2im \gamma)\right|^2& = \frac{2\pi m \gamma}{\sinh(2\pi m \gamma)} \prod_{j=1}^l \lrp{j^2 + (2m \gamma)^2}\,,
	\end{split}
\end{equation}
and we find that
\begin{align}
	{}_s k_{lm}^{\mathrm{KTN},(0)} &= \frac{i(-1)^{s+1} m\gamma \kappa^{2l+1}(l-s)! (l+s)!}{(2 l)!(2l+1)!}\prod_{j=1}^l \lrp{j^2 + (2m \gamma)^2}\,.  
\end{align}
Since all the parameters are real-valued, ${}_s k_{lm}^{\mathrm{KTN},(0)}$ is purely dissipative, including for all values of the NUT charge. This is no longer the case at higher orders in the expansion. In fact, at $\mathcal{O}(\epsilon)$, we obtain a logarithmic contribution and as a result, ${}_s k_{lm}^{\mathrm{KTN},(1)}$ is no longer scheme-independent. A comparison to an EFT approach must be taken into account to rigorously extract the non-logarithmic term. For this reason, we will omit its expression and just include the logarithmic terms as given by
\begin{subequations}
	\begin{align}
		\label{eq:KTNlinearnonLog}
		{}_s k_{lm}^{\mathrm{KTN},(1)} & \neq 0\,,
		\\ \label{eq:KTNlinearLog1}
		{}_s\beta^{\mathrm{KTN},(1)}_{lm}   &= -2(i+\sigma \xi) {}_s k_{lm}^{\mathrm{KTN},(0)}\,,
		\\ \label{eq:KTNlinearLog2}
		{}_s\mathcal{B}^{\mathrm{KTN},(1)}_{lm} &= 0\,.
	\end{align}
\end{subequations}
A defining feature of the response function for Kerr-Taub-NUT is that there is now both a conservative and dissipative contribution given in ${}_s\beta^{\mathrm{KTN},(1)}_{lm}$. This comes from the shift in $\nu$ given by $\Delta l_1 = \sigma \xi$ in \eqref{eq:Renormalized Angular Momentum}. Since $\sigma$ can take values of $\{0,\pm1\}$ in \eqref{eq:sigmacases}, there are cases, such as when $|m|>|s|$, where the dissipative piece vanishes and the response takes the general implicit form of Kerr, modulo the different values of $\kappa$ and $\gamma$ that contain the NUT charge. This would be along the lines of what \cite{Perry:2023wmm} mentions as an extension to their results for Kerr to the case of Kerr-Taub-NUT. However, as one can see, the introduction of a NUT charge makes the response function quite nontrivial.

Finally, we look at quadratic order, where ${}_s k_{lm}^{\mathrm{KTN},(2)}$ and ${}_s\beta^{\mathrm{KTN},(2)}_{lm}$ are both scheme-dependent. We find
\begin{subequations}
	\begin{align}
		\label{eq:KTNquadrnonLog}
		{}_s k_{lm}^{\mathrm{KTN},(2)} & \neq 0 \,,
		\qquad {}_s\beta^{\mathrm{KTN},(2)}_{lm}  \neq 0 \,,
		\\ \label{eq:KTNquadLog2}
		{}_s\mathcal{B}^{\mathrm{KTN},(2)}_{lm}  &= -\sigma\xi {}_s\beta^{\mathrm{KTN},(1)}_{lm} =  2 \sigma \xi (i+\sigma \xi ){}_sk_{lm}^{\mathrm{KTN},(0)}\,.
	\end{align}
\end{subequations}
Here, at this order we find a leading-order non-zero ${}_s\mathcal{B}^{\mathrm{KTN},(2)}_{lm}$, in accordance with the discussion around \eqref{eq:leadingcalB}. For $\sigma\xi=0$, ${}_s\mathcal{B}^{\mathrm{KTN},(2)}_{lm}$ vanishes, and the leading-order $\log^2$ coefficient is instead
\begin{align} \label{eq:KTNquadLogsigma0}
	{}_s\mathcal{B}^{\mathrm{KTN},(3)}_{lm} = -\Delta l_2 {}_s\beta^{\mathrm{KTN},(1)}_{lm}\,,
\end{align}
where we used $\Delta l_2$ from \eqref{eq:Renormalized Angular Momentum}.

In the case of axisymmetric perturbations $m=0$, both the static Love number ${}_s k_{l0}^{\mathrm{KTN},(0)}$ and the logarithmic term at linear order in the frequency ${}_s \beta_{l0}^{\mathrm{KTN},(1)}$ vanish, similar to what happens for Schwarzschild. This is due to the fact that the Gamma function $\Gamma(2i m \gamma -l)$ in the denominator of \eqref{eq:KTNstaticnonLog} becomes $\Gamma(-l)$ which is then directly evaluated at its poles. One can see that a nonzero $m$ (or likewise the rotation parameter) serves as a regulator that causes the tidal response at this order to be nonzero. Therefore, for $m=0$ the next leading terms ${}_s k_{l0}^{\mathrm{KTN},(1)}$ as well as ${}_s \beta_{l0}^{\mathrm{KTN},(2)}$ may be unambiguously extracted. In this case, we find
\begin{align}
	{}_{s}k_{l,m=0}^{\mathrm{KTN},(1)} &= \left(i(1+\kappa+\xi^2)+\sigma \xi \kappa\right)\frac{ (-1)^s\kappa^{2l}(l!)^2 (l+s)!(l-s)!}{2(2 l)!(2l+1)!}\,,
	\\
	{}_{s}\beta_{l,m=0}^{\mathrm{KTN},(2)} &= 
	-(i+\sigma \xi)\left(i\left(1+\xi ^2\right)+\sigma \xi \kappa\right)\frac{(-1)^s\kappa^{2l}(l!)^2 (l+s)! (l-s)!}{(2 l)! (2 l+1)!} \,, \\
	{}_s\mathcal{B}_{l,m=0}^{\mathrm{KTN},(3)} &= -\sigma\xi\, {}_{s}\beta_{l,m=0}^{\mathrm{KTN},(2)} \,. \label{eq:m0quadlog}
\end{align}
These results are novel for a finite NUT charge $\xi\neq 0$. For $\xi=0$ and $s=-2,l=2$, these results are consistent with \cite{Saketh:2023bul}\footnote{Specifically their corresponding equations (3.21) and (3.22).}.

\subsubsection*{Extremal Kerr}

Upon taking the NUT charge to zero and the extremal limit $a=M$, we can compare our tidal response function up to $\mathcal{O}(\epsilon)$ with the one found in \cite{Perry:2024vwz}. Taking the extremal limit requires properly treating the gamma functions in \eqref{eq:KTNstaticnonLog}. In this limit, we find that the logarithmic term takes the form
\begin{align} \label{eq:extremalKerrresponse}
    {}_s \beta^{\mathrm{Extremal\, \,Kerr},(1)}_{lm} &= \frac{(-1)^{s+1} m^{2l+1} (l-s)! (l+s)!}{(2l)!(2l+1)!}\,,
\end{align}
which matches (4.41) in \cite{Perry:2024vwz}. Their result was obtained by solving the Teukolsky equation using the methods of MST, but the solution is found directly at the extremal limit rather than expanding around it \cite{Casals:2018eev}. Therefore, although both  our results (in this work and in \cite{Perry:2024vwz}) are MST-inspired, it is not expected that the non-logarithmic term would match as we cannot obtain their series solution by taking the extremal limit.

%%%%%%%%%%%%%%%%%%%%%%%%%%%%%
\subsubsection*{Taub-NUT}
%%%%%%%%%%%%%%%%%%%%%%%%%%%%%
The tidal response for Taub-NUT can be obtained by taking the rotation parameter to zero. We present the scheme-independent results for general values of the spin, NUT charge and $l$ up to quadratic order
\begin{align} 
	\label{eq:TaubNUTstatic}
	{}_{s}k_{l}^{\mathrm{Taub-NUT},(0)} &= 0\,,
	\\ 
	\label{eq:TaubNUTlinear}
	{}_{s}k_{l}^{\mathrm{Taub-NUT},(1)} &= \left(i(1+\kappa+\xi^2)+\sigma \xi \kappa\right)\frac{ (-1)^s \kappa^{2l}(l!)^2 (l+s)!(l-s)!}{2(2 l)!(2l+1)!}\,,
	\\ 
	{}_{s}\beta_{l}^{\mathrm{Taub-NUT},(0)} &= 0\,,
	\\
	{}_{s}\beta_{l}^{\mathrm{Taub-NUT},(1)} &= 0\,,
	\\ 
	\label{eq:TaubNUTlogquadratric}
	{}_{s}\beta_{l}^{\mathrm{Taub-NUT},(2)} &= -(i+\sigma \xi)\left(i\left(1+\xi ^2\right)+\sigma \xi \kappa\right)\frac{(-1)^s\kappa^{2l}(l!)^2 (l+s)! (l-s)!}{(2 l)! (2 l+1)!}\,,
\end{align}
where we have dropped the subscript $m$ in our notation; note that the response function of Taub-NUT only depends on $m$ through $\sigma$ given in \eqref{eq:sigmacases}. Since both the static Love numbers ${}_{s}k_{l}^{\mathrm{Taub-NUT},(0)}$ and the logarithmic contributions up to first order ${}_{s}\beta_{l}^{\mathrm{Taub-NUT},(1)}$ vanish, the tidal response ${}_{s}k_{l}^{\mathrm{Taub-NUT},(1)}$ and the logarithmic term at second order ${}_{s}\beta_{l}^{\mathrm{Taub-NUT},(2)}$ are unambiguous. Note that ${}_{s}k_{l}^{\mathrm{Taub-NUT},(1)}$ is \emph{not} purely dissipative, but also has a conservative part $\sim \sigma \xi\kappa$; Schwarzschild does not have such a conservative part in its leading-order response.

It has been shown that for the Schwarzschild black hole, the coefficient of the leading logarithm equals $-i\epsilon$ times the leading absorptive coefficient \cite{Combaluzier--Szteinsznaider:2025eoc}. This was also used to fix the flow that describes the response in \cite{Solon:2026ubm}. However, we can see from our results in \eqref{eq:TaubNUTlogquadratric} that this is not the case when there is a nonzero NUT charge.

From \eqref{eq:leadingcalB}, the leading-order $\log^2$ coefficient is found to be
\be
\label{eq:TaubNUTquadlog} \begin{aligned} 
{}_{s}\mathcal{B}_{l}^{\mathrm{Taub-NUT},(3)} &= -\sigma\xi\, {}_{s}\beta_{l}^{\mathrm{Taub-NUT},(2)} & (\sigma\neq 0)\,,\\
{}_{s}\mathcal{B}_{l}^{\mathrm{Taub-NUT},(4)} &= -\Delta l_2\, {}_{s}\beta_{l}^{\mathrm{Taub-NUT},(2)} & (\sigma=0)\,.
 \end{aligned}\ee

\begin{table}[t]
	\centering
	\small
	\resizebox{\textwidth}{!}{%
		\renewcommand{\arraystretch}{1.5}
		\begin{tabular}{|c|c|c|c|c|c|c|c|}
			\hline
			$(s, \,l)$ &  \eqref{eq:SchwLoveuptoOrder2Normalized} & $(2l-1)!! \times$\cite{Solon:2026ubm,Kosmopoulos:2025rfj,Caron-Huot:2025tlq} &  $2^{-\abs{s}/2} l! (2l-1)!!\times$\cite{Combaluzier--Szteinsznaider:2025eoc} &  $4\pi r_0^{2l+1} \times$ \cite{Chakraborty:2025wvs} &  $4\pi r_0^{2l+1} \times$\cite{Katagiri:2024wbg} & $\frac{4\pi r_0^{2l+1}(l!)^2}{(l-2)!(l+2)!} \times$\cite{Kobayashi2025}\\ \hline
			$(0, 0)$ & $4\pi$ & $\checkmark$  & $\checkmark$ & --- & --- & --- \\ \hline
			$(0, 1)$ & $\frac{\pi}{3}$ & $\checkmark$ & $\checkmark$ & --- & ---  & --- \\ \hline
			$(0, 2)$ & $\frac{\pi}{45}$ & $\checkmark$ & $\checkmark$ & $\checkmark$ & --- & --- \\ \hline
			$(0, 3)$ & $\frac{\pi}{700}$ & $\checkmark$ & ---  & --- & --- & ---\\ \hline
			$(2, 2)$ & $\frac{2\pi}{15}$ & $\checkmark$  & $\checkmark$ & $\checkmark$& $\checkmark$ & $\checkmark$ \\ \hline
			$(2, 3)$ & $\frac{\pi}{210}$ & $\checkmark$ & $\checkmark$ & --- & $\checkmark$ & $\checkmark$ \\ \hline
			$(2, 4)$ & $\frac{\pi}{4410}$ & $\checkmark$ & $\checkmark$ & --- &  $\checkmark$ & $\checkmark$ \\
			\hline
	\end{tabular}}
	\caption{Comparison of the leading logarithmic term in \eqref{eq:SchwLoveuptoOrder2Normalized} with previous results in the literature. The second column lists the numerical coefficient of $r_0^{2l+3}\omega^2\log(r/r_0)$ in \eqref{eq:SchwLoveuptoOrder2Normalized}. Checkmarks (\checkmark) denote agreement once the literature results are multiplied by the respective normalization factors shown in the column headers. Dashes (---) indicate modes $(s, l)$ not computed in the corresponding reference. These prefactors account for distinct conventions in the definition of tidal Love numbers and multipole normalizations: \cite{Solon:2026ubm,Kosmopoulos:2025rfj,Caron-Huot:2025tlq} and \cite{Combaluzier--Szteinsznaider:2025eoc} include the factor of $4\pi r_0^{2l+1}$ present in \eqref{eq:SchwLoveuptoOrder2Normalized} but differ by factors of $(2l-1)!!$ and ${2^{-\abs{s}/2} l! (2l-1)!!}$, respectively; \cite{Katagiri:2024wbg,Chakraborty:2025wvs} omit the $4\pi r_0^{2l+1}$ factor; and \cite{Kobayashi2025} requires the spin-2 normalization factor $\frac{4\pi r_0^{2l+1}(l!)^2}{(l-2)!(l+2)!}$ to match \eqref{eq:SchwLoveuptoOrder2Normalized}, as their calculation is formulated in terms of Regge-Wheeler perturbations. Note that while the low-frequency MST expansion in Section~\ref{subsec:Low-frequency expansion of the solutions} formally excludes $(s,l)=(0,0)$, evaluating \labelcref{eq:SchwLoveuptoOrder2Normalized} at $(s,l)=(0,0)$ reproduces the exact result in the literature.}
	\label{tab:Schwarzschild Love Numbers}
\end{table}

%%%%%%%%%%%%%%%%%%%%%%%%%%%%%
\subsubsection*{Schwarzschild}
%%%%%%%%%%%%%%%%%%%%%%%%%%%%%
In the Schwarzschild limit with $\xi=0$ and $\chi=0$, we find similar results to those of Taub-NUT:
\begin{align} 
	\label{eq:Schwstatic}
	{}_{s}k_{l}^{\mathrm{Schw},(0)} &= 0\,,
	\\ 
	\label{eq:Schwlinear}
	{}_{s}k_{l}^{\mathrm{Schw},(1)} &= \frac{i(-1)^s (l!)^2 (l-s)! (l+s)!}{ (2 l)!(2l+1)!}\,,
	\\ 
	{}_{s}\beta_{l}^{\mathrm{Schw},(0)} &= {}_{s}\beta_{l}^{\mathrm{Schw},(1)} = 0
	\\ 
	\label{eq:Schwlogquadratric}
	{}_{s}\beta_{l}^{\mathrm{Schw},(2)} &=  -i\ {}_{s}k_{l}^{\mathrm{Schw},(1)}\,,
\end{align}
which is valid for general values of $s$ and $l$. Second-order logarithmic contributions to the tidal response have previously been studied and we now compare our expressions with those found in the literature, which we have summarized in Table~\ref{tab:Schwarzschild Love Numbers}. To facilitate this comparison, it is useful to rewrite \eqref{eq:Schwlogquadratric} by multiplying it by $4 \pi r_0^{2l+1}$, which accounts for a normalization convention common in the works discussed below. Thus, our result written in the form of \eqref{eq:responsedefinition} reads
\begin{align} \label{eq:SchwLoveuptoOrder2Normalized}
	{}_{s}\mathcal{F}_{l}^{\mathrm{Schw}} &= 4\pi r_0^{2l+1}\frac{ (-1)^s (l!)^2 (l-s)! (l+s)!}{ (2 l)!(2l+1)!}\left(i r_0 \omega +r_0^2 \omega^2 \log \left(\frac{r}{r_0}\right)\right),
\end{align}
where we have used $\epsilon = 2M \omega$ and $r_0 = 2M$. We first compare with the work of \cite{Chakraborty:2025wvs}, which solves the Teukolsky formalism in advanced null coordinates. This leads to recurrence relations for the radial function that can be solved order-by-order in the frequency. Due to technical challenges, that approach is restricted to specific values of $s$ and $l$. For $(s,l)=(-2,2)$ and $(s,l)=(0,2)$, the logarithmic term of our result in \eqref{eq:Schwlogquadratric} yields
\begin{align}
	\epsilon^2\, {}_{-2}\beta_{2}^{\mathrm{Schw},(2)} = \frac{2}{15}M^2 \omega^2 , \qquad \epsilon^2\, {}_{0}\beta_{2}^{\mathrm{Schw},(2)} = \frac{1}{45}M^2 \omega^2 \,,
\end{align}
where we have substituted $\epsilon=2M\omega$. This precisely matches the logarithmic terms in (32) and (A20) of \cite{Chakraborty:2025wvs}.

A second approach constructs an EFT that models compact objects as thin shells \cite{Kosmopoulos:2025rfj}. Within this formalism, the authors compute the Love numbers of the Schwarzschild black hole and find that the scheme-independent coefficients organize into sums of Riemann zeta values. Building on this result, subsequent work showed that this sum admits a closed form \cite{Caron-Huot:2025tlq,Solon:2026ubm}. We find that our result in \eqref{eq:SchwLoveuptoOrder2Normalized} matches their closed-form expression for any spin $s$, up to an overall factor of $(2l-1)!!$.

A third method developed in \cite{Combaluzier--Szteinsznaider:2025eoc} matches general relativistic results to a point-particle EFT description of black holes, obtaining the logarithmic term of the dynamical Love numbers for Schwarzschild black holes at specific values of the spin and harmonic number. Specifically, their results differ from \eqref{eq:SchwLoveuptoOrder2Normalized} by a factor of $2^{-\abs{s}/2} l! (2l-1)!!$, indicating that our respective approaches adopt different overall normalization conventions. Furthermore, \cite{Combaluzier--Szteinsznaider:2025eoc} differs from \cite{Solon:2026ubm,Caron-Huot:2025tlq,Kosmopoulos:2025rfj} by a factor of $2^{-\abs{s}/2} l!$, confirming that these different works also rely on distinct normalizations.

Similarly, \cite{Kobayashi2025} applies the MST formalism to odd-parity Regge-Wheeler perturbations matched to worldline EFT; their leading logarithmic term (eqs. (3.29) and (3.31) of \cite{Kobayashi2025}) reproduces our spin-2 result in \eqref{eq:SchwLoveuptoOrder2Normalized} for all $l \ge 2$ upon multiplying by $\frac{4\pi r_0^{2l+1}(l!)^2}{(l-2)!(l+2)!}$, which accounts for both the $4\pi r_0^{2l+1}$ normalization and the Regge-Wheeler-to-Teukolsky conversion factor. The approach presented in \cite{Katagiri:2024wbg} computes the Schwarzschild logarithmic term directly by solving the linearized Einstein equations in the case of gravitational perturbations; their result matches ours in the spin-2 case.

Finally, we can again read off the leading-order $\log^2$ term as
\be\label{eq:Schwquadlog} {}_{s}\mathcal{B}_{l}^{\mathrm{Schw},(4)} = - \Delta l_2\, {}_{s}\beta_{l}^{\mathrm{Schw},(2)},\ee
which is in agreement with \cite{Solon:2026ubm}, up to the normalization factor as discussed above.

\section*{Acknowledgements}

We would like to thank Nikolay Bobev, Pablo Cano, Sumanta Chakraborty, Dimitrios Kosmopoulos, Luca Santoni and Davide Usseglio for interesting discussions.
MD is funded by the Postdoctoral Fellows of the Research Foundation Flanders (FWO) grant (1235324N)
and by the European Union's Horizon Europe research and innovation programme under the Marie Sk\l{}odowska-Curie grant agreement No. 101206221.
D.R.M.\ acknowledges support from the IBOF grant IBOF/21/084, Leuven Gravity Institute grant TPU-E6297-Incubatiefinanciering Inst LGI, and FWO grant QPG-3E4102-HERTOG-FWO-PROJECT TEAM ET.
The authors acknowledge support by the Research Foundation Flanders (FWO) with grants G094523N and G003523N as well as C16/25/010 from KU Leuven.

	\bibliographystyle{JHEP}
	\bibliography{Gravitiesv2.bib}

\providecommand{\href}[2]{#2}\begingroup\raggedright\begin{thebibliography}{10}

\bibitem{Binnington:2009bb}
T.~Binnington and E.~Poisson, \emph{{Relativistic theory of tidal Love
  numbers}}, \href{http://dx.doi.org/10.1103/PhysRevD.80.084018}{\emph{Phys.
  Rev. D} {\bfseries 80} (2009) 084018},
  [\href{https://arxiv.org/abs/0906.1366}{{\ttfamily 0906.1366}}].

\bibitem{Damour:2009vw}
T.~Damour and A.~Nagar, \emph{{Relativistic tidal properties of neutron
  stars}}, \href{http://dx.doi.org/10.1103/PhysRevD.80.084035}{\emph{Phys. Rev.
  D} {\bfseries 80} (2009) 084035},
  [\href{https://arxiv.org/abs/0906.0096}{{\ttfamily 0906.0096}}].

\bibitem{Kol:2011vg}
B.~Kol and M.~Smolkin, \emph{{Black hole stereotyping: Induced gravito-static
  polarization}}, \href{http://dx.doi.org/10.1007/JHEP02(2012)010}{\emph{JHEP}
  {\bfseries 02} (2012) 010},
  [\href{https://arxiv.org/abs/1110.3764}{{\ttfamily 1110.3764}}].

\bibitem{Gurlebeck:2015xpa}
N.~G{\"u}rlebeck, \emph{{No-hair theorem for Black Holes in Astrophysical
  Environments}},
  \href{http://dx.doi.org/10.1103/PhysRevLett.114.151102}{\emph{Phys. Rev.
  Lett.} {\bfseries 114} (2015) 151102},
  [\href{https://arxiv.org/abs/1503.03240}{{\ttfamily 1503.03240}}].

\bibitem{Poisson:2014gka}
E.~Poisson, \emph{{Tidal deformation of a slowly rotating black hole}},
  \href{http://dx.doi.org/10.1103/PhysRevD.91.044004}{\emph{Phys. Rev. D}
  {\bfseries 91} (2015) 044004},
  [\href{https://arxiv.org/abs/1411.4711}{{\ttfamily 1411.4711}}].

\bibitem{Pani:2015hfa}
P.~Pani, L.~Gualtieri, A.~Maselli and V.~Ferrari, \emph{{Tidal deformations of
  a spinning compact object}},
  \href{http://dx.doi.org/10.1103/PhysRevD.92.024010}{\emph{Phys. Rev. D}
  {\bfseries 92} (2015) 024010},
  [\href{https://arxiv.org/abs/1503.07365}{{\ttfamily 1503.07365}}].

\bibitem{Landry:2015zfa}
P.~Landry and E.~Poisson, \emph{{Tidal deformation of a slowly rotating
  material body. External metric}},
  \href{http://dx.doi.org/10.1103/PhysRevD.91.104018}{\emph{Phys. Rev. D}
  {\bfseries 91} (2015) 104018},
  [\href{https://arxiv.org/abs/1503.07366}{{\ttfamily 1503.07366}}].

\bibitem{LeTiec:2020bos}
A.~Le~Tiec, M.~Casals and E.~Franzin, \emph{{Tidal Love Numbers of Kerr Black
  Holes}}, \href{http://dx.doi.org/10.1103/PhysRevD.103.084021}{\emph{Phys.
  Rev. D} {\bfseries 103} (2021) 084021},
  [\href{https://arxiv.org/abs/2010.15795}{{\ttfamily 2010.15795}}].

\bibitem{Chia:2020yla}
H.~S. Chia, \emph{{Tidal deformation and dissipation of rotating black holes}},
  \href{http://dx.doi.org/10.1103/PhysRevD.104.024013}{\emph{Phys. Rev. D}
  {\bfseries 104} (2021) 024013},
  [\href{https://arxiv.org/abs/2010.07300}{{\ttfamily 2010.07300}}].

\bibitem{LeTiec:2020spy}
A.~Le~Tiec and M.~Casals, \emph{{Spinning Black Holes Fall in Love}},
  \href{http://dx.doi.org/10.1103/PhysRevLett.126.131102}{\emph{Phys. Rev.
  Lett.} {\bfseries 126} (2021) 131102},
  [\href{https://arxiv.org/abs/2007.00214}{{\ttfamily 2007.00214}}].

\bibitem{Bhatt:2023zsy}
R.~P. Bhatt, S.~Chakraborty and S.~Bose, \emph{{Addressing issues in defining
  the Love numbers for black holes}},
  \href{http://dx.doi.org/10.1103/PhysRevD.108.084013}{\emph{Phys. Rev. D}
  {\bfseries 108} (2023) 084013},
  [\href{https://arxiv.org/abs/2306.13627}{{\ttfamily 2306.13627}}].

\bibitem{Hui:2021vcv}
L.~Hui, A.~Joyce, R.~Penco, L.~Santoni and A.~R. Solomon, \emph{{Ladder
  symmetries of black holes. Implications for love numbers and no-hair
  theorems}},
  \href{http://dx.doi.org/10.1088/1475-7516/2022/01/032}{\emph{JCAP} {\bfseries
  01} (2022) 032}, [\href{https://arxiv.org/abs/2105.01069}{{\ttfamily
  2105.01069}}].

\bibitem{Hui:2022vbh}
L.~Hui, A.~Joyce, R.~Penco, L.~Santoni and A.~R. Solomon, \emph{{Near-zone
  symmetries of Kerr black holes}},
  \href{http://dx.doi.org/10.1007/JHEP09(2022)049}{\emph{JHEP} {\bfseries 09}
  (2022) 049}, [\href{https://arxiv.org/abs/2203.08832}{{\ttfamily
  2203.08832}}].

\bibitem{BenAchour:2022uqo}
J.~Ben~Achour, E.~R. Livine, S.~Mukohyama and J.-P. Uzan, \emph{{Hidden
  symmetry of the static response of black holes: applications to Love
  numbers}}, \href{http://dx.doi.org/10.1007/JHEP07(2022)112}{\emph{JHEP}
  {\bfseries 07} (2022) 112},
  [\href{https://arxiv.org/abs/2202.12828}{{\ttfamily 2202.12828}}].

\bibitem{Berens:2022ebl}
R.~Berens, L.~Hui and Z.~Sun, \emph{{Ladder symmetries of black holes and de
  Sitter space: love numbers and quasinormal modes}},
  \href{http://dx.doi.org/10.1088/1475-7516/2023/06/056}{\emph{JCAP} {\bfseries
  06} (2023) 056}, [\href{https://arxiv.org/abs/2212.09367}{{\ttfamily
  2212.09367}}].

\bibitem{Katagiri:2022vyz}
T.~Katagiri, M.~Kimura, H.~Nakano and K.~Omukai, \emph{{Vanishing Love numbers
  of black holes in general relativity: From spacetime conformal symmetry of a
  two-dimensional reduced geometry}},
  \href{http://dx.doi.org/10.1103/PhysRevD.107.124030}{\emph{Phys. Rev. D}
  {\bfseries 107} (2023) 124030},
  [\href{https://arxiv.org/abs/2209.10469}{{\ttfamily 2209.10469}}].

\bibitem{Sharma:2024hlz}
C.~Sharma, R.~Ghosh and S.~Sarkar, \emph{{Exploring ladder symmetry and Love
  numbers for static and rotating black holes}},
  \href{http://dx.doi.org/10.1103/PhysRevD.109.L041505}{\emph{Phys. Rev. D}
  {\bfseries 109} (2024) L041505},
  [\href{https://arxiv.org/abs/2401.00703}{{\ttfamily 2401.00703}}].

\bibitem{Kehagias:2024rtz}
A.~Kehagias and A.~Riotto, \emph{{Black holes in a gravitational field: the
  non-linear static love number of Schwarzschild black holes vanishes}},
  \href{http://dx.doi.org/10.1088/1475-7516/2025/05/039}{\emph{JCAP} {\bfseries
  05} (2025) 039}, [\href{https://arxiv.org/abs/2410.11014}{{\ttfamily
  2410.11014}}].

\bibitem{Gounis:2024hcm}
L.~R. Gounis, A.~Kehagias and A.~Riotto, \emph{{The vanishing of the non-linear
  static love number of Kerr black holes and the role of symmetries}},
  \href{http://dx.doi.org/10.1088/1475-7516/2025/03/002}{\emph{JCAP} {\bfseries
  03} (2025) 002}, [\href{https://arxiv.org/abs/2412.08249}{{\ttfamily
  2412.08249}}].

\bibitem{Lupsasca:2025pnt}
A.~Lupsasca, \emph{{Why there is no Love in black holes}},
  \href{https://arxiv.org/abs/2506.05298}{{\ttfamily 2506.05298}}.

\bibitem{Bhatt:2024rpx}
R.~P. Bhatt, S.~Chakraborty and S.~Bose, \emph{{Response of a Kerr black hole
  to a generic tidal perturbation}},
  \href{https://arxiv.org/abs/2412.15117}{{\ttfamily 2412.15117}}.

\bibitem{Charalambous:2021mea}
P.~Charalambous, S.~Dubovsky and M.~M. Ivanov, \emph{{On the Vanishing of Love
  Numbers for Kerr Black Holes}},
  \href{http://dx.doi.org/10.1007/JHEP05(2021)038}{\emph{JHEP} {\bfseries 05}
  (2021) 038}, [\href{https://arxiv.org/abs/2102.08917}{{\ttfamily
  2102.08917}}].

\bibitem{Bhatt:2024yyz}
R.~P. Bhatt, S.~Chakraborty and S.~Bose, \emph{{Rotating black holes experience
  dynamical tides}},
  \href{http://dx.doi.org/10.1103/PhysRevD.111.L041504}{\emph{Phys. Rev. D}
  {\bfseries 111} (2025) L041504},
  [\href{https://arxiv.org/abs/2406.09543}{{\ttfamily 2406.09543}}].

\bibitem{Perry:2023wmm}
M.~Perry and M.~J. Rodriguez, \emph{{Dynamical Love Numbers for Kerr Black
  Holes}},  \href{https://arxiv.org/abs/2310.03660}{{\ttfamily 2310.03660}}.

\bibitem{Mano:1996mf}
S.~Mano, H.~Suzuki and E.~Takasugi, \emph{{Analytic solutions of the
  Regge-Wheeler equation and the postMinkowskian expansion}},
  \href{http://dx.doi.org/10.1143/PTP.96.549}{\emph{Prog. Theor. Phys.}
  {\bfseries 96} (1996) 549--566},
  [\href{https://arxiv.org/abs/gr-qc/9605057}{{\ttfamily gr-qc/9605057}}].

\bibitem{Mano:1996vt}
S.~Mano, H.~Suzuki and E.~Takasugi, \emph{{Analytic solutions of the Teukolsky
  equation and their low frequency expansions}},
  \href{http://dx.doi.org/10.1143/PTP.95.1079}{\emph{Prog. Theor. Phys.}
  {\bfseries 95} (1996) 1079--1096},
  [\href{https://arxiv.org/abs/gr-qc/9603020}{{\ttfamily gr-qc/9603020}}].

\bibitem{Mano:1996gn}
S.~Mano and E.~Takasugi, \emph{{Analytic solutions of the Teukolsky equation
  and their properties}},
  \href{http://dx.doi.org/10.1143/PTP.97.213}{\emph{Prog. Theor. Phys.}
  {\bfseries 97} (1997) 213--232},
  [\href{https://arxiv.org/abs/gr-qc/9611014}{{\ttfamily gr-qc/9611014}}].

\bibitem{Ivanov:2022hlo}
M.~M. Ivanov and Z.~Zhou, \emph{{Revisiting the matching of black hole tidal
  responses: A systematic study of relativistic and logarithmic corrections}},
  \href{http://dx.doi.org/10.1103/PhysRevD.107.084030}{\emph{Phys. Rev. D}
  {\bfseries 107} (2023) 084030},
  [\href{https://arxiv.org/abs/2208.08459}{{\ttfamily 2208.08459}}].

\bibitem{Saketh:2023bul}
M.~V.~S. Saketh, Z.~Zhou and M.~M. Ivanov, \emph{{Dynamical tidal response of
  Kerr black holes from scattering amplitudes}},
  \href{http://dx.doi.org/10.1103/PhysRevD.109.064058}{\emph{Phys. Rev. D}
  {\bfseries 109} (2024) 064058},
  [\href{https://arxiv.org/abs/2307.10391}{{\ttfamily 2307.10391}}].

\bibitem{Chakraborty:2026dox}
S.~Chakraborty, M.~V.~S. Saketh, T.~Hinderer and J.~Steinhoff, \emph{{Dynamical
  tidal Love numbers of black holes under generic perturbations: Connecting
  black hole perturbation theory with effective field theory}},
  \href{https://arxiv.org/abs/2605.00693}{{\ttfamily 2605.00693}}.

\bibitem{Casals:2018eev}
M.~Casals and P.~Zimmerman, \emph{{Perturbations of an extremal Kerr spacetime:
  Analytic framework and late-time tails}},
  \href{http://dx.doi.org/10.1103/PhysRevD.100.124027}{\emph{Phys. Rev. D}
  {\bfseries 100} (2019) 124027},
  [\href{https://arxiv.org/abs/1801.05830}{{\ttfamily 1801.05830}}].

\bibitem{Perry:2024vwz}
M.~Perry and M.~J. Rodriguez, \emph{{Love Numbers for Extremal Kerr Black
  Hole}},  \href{https://arxiv.org/abs/2412.19699}{{\ttfamily 2412.19699}}.

\bibitem{Kobayashi2025}
H.~Kobayashi, S.~Mukohyama, N.~Oshita, K.~Takahashi and V.~Yingcharoenrat,
  \emph{{Dynamical tidal response of nonrotating black holes: Connecting the
  Mano-Suzuki-Takasugi formalism and worldline EFT}},
  \href{http://dx.doi.org/10.1103/4ql9-mgj5}{\emph{Phys. Rev. D} {\bfseries
  113} (2026) 084011}, [\href{https://arxiv.org/abs/2511.12580}{{\ttfamily
  2511.12580}}].

\bibitem{Lee:2023jfi}
B.-H. Lee, W.~Lee and Y.-H. Qi, \emph{{Superradiance in the Kerr-Taub-NUT
  spacetime}},  \href{https://arxiv.org/abs/2311.10559}{{\ttfamily
  2311.10559}}.

\bibitem{Mukherjee:2020how}
S.~Mukherjee and S.~Chakraborty, \emph{{Multipole moments of compact objects
  with NUT charge: Theoretical and observational implications}},
  \href{http://dx.doi.org/10.1103/PhysRevD.102.124058}{\emph{Phys. Rev. D}
  {\bfseries 102} (2020) 124058},
  [\href{https://arxiv.org/abs/2008.06891}{{\ttfamily 2008.06891}}].

\bibitem{Katagiri:2024wbg}
T.~Katagiri, K.~Yagi and V.~Cardoso, \emph{{Relativistic dynamical tides:
  Subtleties and calibration}},
  \href{http://dx.doi.org/10.1103/PhysRevD.111.084080}{\emph{Phys. Rev. D}
  {\bfseries 111} (2025) 084080},
  [\href{https://arxiv.org/abs/2409.18034}{{\ttfamily 2409.18034}}].

\bibitem{Combaluzier--Szteinsznaider:2025eoc}
O.~Combaluzier-Szteinsznaider, D.~Glazer, A.~Joyce, M.~J. Rodriguez and
  L.~Santoni, \emph{{Dynamical tidal response of Schwarzschild Black Holes}},
  \href{http://dx.doi.org/10.1007/JHEP06(2026)032}{\emph{JHEP} {\bfseries 06}
  (2026) 032}, [\href{https://arxiv.org/abs/2511.02372}{{\ttfamily
  2511.02372}}].

\bibitem{Rodriguez:2026iot}
M.~J. Rodr{\'\i}guez, L.~Santoni and A.~R. Solomon, \emph{{Love numbers of
  black holes and compact objects}},
  \href{https://arxiv.org/abs/2604.08653}{{\ttfamily 2604.08653}}.

\bibitem{Chakraborty:2026qru}
S.~Chakraborty and P.~Pani, \emph{{Tidal Response of Compact Objects}},
  \href{https://arxiv.org/abs/2604.08679}{{\ttfamily 2604.08679}}.

\bibitem{Iliesiu:2020qvm}
L.~V. Iliesiu and G.~J. Turiaci, \emph{{The statistical mechanics of
  near-extremal black holes}},
  \href{http://dx.doi.org/10.1007/JHEP05(2021)145}{\emph{JHEP} {\bfseries 05}
  (2021) 145}, [\href{https://arxiv.org/abs/2003.02860}{{\ttfamily
  2003.02860}}].

\bibitem{Bhattacharjee:2026nmo}
A.~Bhattacharjee, M.~Saha and M.~V.~S. Saketh, \emph{{Quantum Love and ringdown
  near extremality}},  \href{https://arxiv.org/abs/2610.03708}{{\ttfamily
  2610.03708}}.

\bibitem{Cano:2026scd}
P.~A. Cano, M.~David, R.~Emparan and S.~Trezzi, \emph{{Love at First Loop:
  Quantum Deformability of Near-Extremal Black Holes}},
  \href{https://arxiv.org/abs/2610.17259}{{\ttfamily 2610.17259}}.

\bibitem{Solon:2026ubm}
M.~P. Solon, \emph{{Universal Closed Form for Dynamical Love Numbers of Black
  Holes}},  \href{https://arxiv.org/abs/2606.19281}{{\ttfamily 2606.19281}}.

\bibitem{Plebanski:1976gy}
J.~F. Plebanski and M.~Demianski, \emph{{Rotating, charged, and uniformly
  accelerating mass in general relativity}},
  \href{http://dx.doi.org/10.1016/0003-4916(76)90240-2}{\emph{Annals Phys.}
  {\bfseries 98} (1976) 98--127}.

\bibitem{Kofron:2015gli}
D.~Kofro{\v{n}}, \emph{{Separability of test fields equations on the C -metric
  background}}, \href{http://dx.doi.org/10.1103/PhysRevD.92.124064}{\emph{Phys.
  Rev. D} {\bfseries 92} (2015) 124064},
  [\href{https://arxiv.org/abs/1603.01451}{{\ttfamily 1603.01451}}].

\bibitem{Kofron:2016dyk}
D.~Kofro{\v{n}}, \emph{{Separability of test fields equations on the C-metric
  background II. Rotating case and the Meissner effect}},
  \href{http://dx.doi.org/10.1103/PhysRevD.93.104012}{\emph{Phys. Rev. D}
  {\bfseries 93} (2016) 104012},
  [\href{https://arxiv.org/abs/1604.05638}{{\ttfamily 1604.05638}}].

\bibitem{Cardoso:2017cfl}
V.~Cardoso, E.~Franzin, A.~Maselli, P.~Pani and G.~Raposo, \emph{{Testing
  strong-field gravity with tidal Love numbers}},
  \href{http://dx.doi.org/10.1103/PhysRevD.95.084014}{\emph{Phys. Rev. D}
  {\bfseries 95} (2017) 084014},
  [\href{https://arxiv.org/abs/1701.01116}{{\ttfamily 1701.01116}}].

\bibitem{Yazadjiev:2018xxk}
S.~S. Yazadjiev, D.~D. Doneva and K.~D. Kokkotas, \emph{{Tidal Love numbers of
  neutron stars in $f(R)$ gravity}},
  \href{http://dx.doi.org/10.1140/epjc/s10052-018-6285-z}{\emph{Eur. Phys. J.
  C} {\bfseries 78} (2018) 818},
  [\href{https://arxiv.org/abs/1803.09534}{{\ttfamily 1803.09534}}].

\bibitem{Cardoso:2018ptl}
V.~Cardoso, M.~Kimura, A.~Maselli and L.~Senatore, \emph{{Black Holes in an
  Effective Field Theory Extension of General Relativity}},
  \href{http://dx.doi.org/10.1103/PhysRevLett.121.251105}{\emph{Phys. Rev.
  Lett.} {\bfseries 121} (2018) 251105},
  [\href{https://arxiv.org/abs/1808.08962}{{\ttfamily 1808.08962}}].

\bibitem{Chakravarti:2018vlt}
K.~Chakravarti, S.~Chakraborty, S.~Bose and S.~SenGupta, \emph{{Tidal Love
  numbers of black holes and neutron stars in the presence of higher
  dimensions: Implications of GW170817}},
  \href{http://dx.doi.org/10.1103/PhysRevD.99.024036}{\emph{Phys. Rev. D}
  {\bfseries 99} (2019) 024036},
  [\href{https://arxiv.org/abs/1811.11364}{{\ttfamily 1811.11364}}].

\bibitem{Cai:2019npx}
S.~Cai and K.-D. Wang, \emph{{Non-vanishing of tidal Love numbers}},
  \href{https://arxiv.org/abs/1906.06850}{{\ttfamily 1906.06850}}.

\bibitem{DeLuca:2022tkm}
V.~De~Luca, J.~Khoury and S.~S.~C. Wong, \emph{{Implications of the weak
  gravity conjecture for tidal Love numbers of black holes}},
  \href{http://dx.doi.org/10.1103/PhysRevD.108.044066}{\emph{Phys. Rev. D}
  {\bfseries 108} (2023) 044066},
  [\href{https://arxiv.org/abs/2211.14325}{{\ttfamily 2211.14325}}].

\bibitem{Katagiri:2023umb}
T.~Katagiri, T.~Ikeda and V.~Cardoso, \emph{{Parametrized Love numbers of
  nonrotating black holes}},
  \href{http://dx.doi.org/10.1103/PhysRevD.109.044067}{\emph{Phys. Rev. D}
  {\bfseries 109} (2024) 044067},
  [\href{https://arxiv.org/abs/2310.19705}{{\ttfamily 2310.19705}}].

\bibitem{Katagiri:2024fpn}
T.~Katagiri, V.~Cardoso, T.~Ikeda and K.~Yagi, \emph{{Tidal response beyond
  vacuum general relativity with a canonical definition}},
  \href{http://dx.doi.org/10.1103/PhysRevD.111.084081}{\emph{Phys. Rev. D}
  {\bfseries 111} (2025) 084081},
  [\href{https://arxiv.org/abs/2410.02531}{{\ttfamily 2410.02531}}].

\bibitem{Chakraborty:2024gcr}
S.~Chakraborty, G.~Comp{\`e}re and L.~Machet, \emph{{Tidal Love numbers and
  quasinormal modes of the Schwarzschild-Hernquist black hole}},
  \href{http://dx.doi.org/10.1103/4p2c-rwdh}{\emph{Phys. Rev. D} {\bfseries
  112} (2025) 024015}, [\href{https://arxiv.org/abs/2412.14831}{{\ttfamily
  2412.14831}}].

\bibitem{Barbosa:2025uau}
S.~Barbosa, P.~Brax, S.~Fichet and L.~de~Souza, \emph{{Running Love numbers and
  the Effective Field Theory of gravity}},
  \href{http://dx.doi.org/10.1088/1475-7516/2025/07/071}{\emph{JCAP} {\bfseries
  07} (2025) 071}, [\href{https://arxiv.org/abs/2501.18684}{{\ttfamily
  2501.18684}}].

\bibitem{Diedrichs:2025vhv}
R.~F. Diedrichs, S.~Tsujikawa and K.~Yagi, \emph{{Tidal Love numbers of neutron
  stars in Horndeski theories}},
  \href{http://dx.doi.org/10.1103/cmb4-chn3}{\emph{Phys. Rev. D} {\bfseries
  112} (2025) 044023}, [\href{https://arxiv.org/abs/2501.07998}{{\ttfamily
  2501.07998}}].

\bibitem{Cano:2025zyk}
P.~A. Cano, \emph{{Love numbers beyond GR from the modified Teukolsky
  equation}}, \href{http://dx.doi.org/10.1007/JHEP07(2025)152}{\emph{JHEP}
  {\bfseries 07} (2025) 152},
  [\href{https://arxiv.org/abs/2502.20185}{{\ttfamily 2502.20185}}].

\bibitem{Bini:2003sy}
D.~Bini, C.~Cherubini, R.~T. Jantzen and B.~Mashhoon, \emph{{Massless field
  perturbations and gravitomagnetism in the Kerr-Taub-NUT space-time}},
  \href{http://dx.doi.org/10.1103/PhysRevD.67.084013}{\emph{Phys. Rev. D}
  {\bfseries 67} (2003) 084013},
  [\href{https://arxiv.org/abs/gr-qc/0301080}{{\ttfamily gr-qc/0301080}}].

\bibitem{Bini:2003bm}
D.~Bini, C.~Cherubini, R.~T. Jantzen and B.~Mashhoon, \emph{{Gravitomagnetism
  in the Kerr-Newman-Taub-NUT space-time}},
  \href{http://dx.doi.org/10.1088/0264-9381/20/3/305}{\emph{Class. Quant.
  Grav.} {\bfseries 20} (2003) 457--468},
  [\href{https://arxiv.org/abs/gr-qc/0301055}{{\ttfamily gr-qc/0301055}}].

\bibitem{Misner:1963fr}
C.~W. Misner, \emph{{The Flatter regions of Newman, Unti and Tamburino's
  generalized Schwarzschild space}},
  \href{http://dx.doi.org/10.1063/1.1704019}{\emph{J. Math. Phys.} {\bfseries
  4} (1963) 924--938}.

\bibitem{Bonnor:1969ala}
W.~B. Bonnor, \emph{{A new interpretation of the NUT metric in general
  relativity}}, \href{http://dx.doi.org/10.1017/s0305004100044807}{\emph{Math.
  Proc. Cambridge Phil. Soc.} {\bfseries 66} (1969) 145--151}.

\bibitem{Manko:2005nm}
V.~S. Manko and E.~Ruiz, \emph{{Physical interpretation of NUT solution}},
  \href{http://dx.doi.org/10.1088/0264-9381/22/17/014}{\emph{Class. Quant.
  Grav.} {\bfseries 22} (2005) 3555--3560},
  [\href{https://arxiv.org/abs/gr-qc/0505001}{{\ttfamily gr-qc/0505001}}].

\bibitem{Geroch:1970cd}
R.~P. Geroch, \emph{{Multipole moments. II. Curved space}},
  \href{http://dx.doi.org/10.1063/1.1665427}{\emph{J. Math. Phys.} {\bfseries
  11} (1970) 2580--2588}.

\bibitem{Hansen:1974zz}
R.~O. Hansen, \emph{{Multipole moments of stationary space-times}},
  \href{http://dx.doi.org/10.1063/1.1666501}{\emph{J. Math. Phys.} {\bfseries
  15} (1974) 46--52}.

\bibitem{Thorne:1980ru}
K.~S. Thorne, \emph{{Multipole Expansions of Gravitational Radiation}},
  \href{http://dx.doi.org/10.1103/RevModPhys.52.299}{\emph{Rev. Mod. Phys.}
  {\bfseries 52} (1980) 299--339}.

\bibitem{1983GReGr..15..737G}
Y.~{G{\"u}rsel}, \emph{{Multipole moments for stationary systems: The
  equivalence of the Geroch-Hansen formulation and the Thorne formulation}},
  \href{http://dx.doi.org/10.1007/BF01031881}{\emph{General Relativity and
  Gravitation} {\bfseries 15} (Aug., 1983) 737--754}.

\bibitem{Mayerson:2022ekj}
D.~R. Mayerson, \emph{{Gravitational multipoles in general stationary
  spacetimes}},
  \href{http://dx.doi.org/10.21468/SciPostPhys.15.4.154}{\emph{SciPost Phys.}
  {\bfseries 15} (2023) 154},
  [\href{https://arxiv.org/abs/2210.05687}{{\ttfamily 2210.05687}}].

\bibitem{jefmathesis}
J.~Vermeiren, \emph{{Constructing four-dimensional black hole microstates}},
  master's thesis, KU Leuven, 2024.

\bibitem{Press:1973zz}
W.~H. Press and S.~A. Teukolsky, \emph{{Perturbations of a Rotating Black Hole.
  II. Dynamical Stability of the Kerr Metric}},
  \href{http://dx.doi.org/10.1086/152445}{\emph{Astrophys. J.} {\bfseries 185}
  (1973) 649--674}.

\bibitem{Press:1971wr}
W.~H. Press, \emph{{Long Wave Trains of Gravitational Waves from a Vibrating
  Black Hole}}, \href{http://dx.doi.org/10.1086/180849}{\emph{Astrophys. J.
  Lett.} {\bfseries 170} (1971) L105--L108}.

\bibitem{breuer:1977}
R.~A. Breuer, M.~P. Ryan and S.~Waller, \emph{Some properties of spin-weighted
  spheroidal harmonics}, {\emph{Proceedings of the Royal Society of London.
  Series A, Mathematical and Physical Sciences} {\bfseries 358} (1977) 71--86}.

\bibitem{Sasaki:2003xr}
M.~Sasaki and H.~Tagoshi, \emph{{Analytic black hole perturbation approach to
  gravitational radiation}},
  \href{http://dx.doi.org/10.12942/lrr-2003-6}{\emph{Living Rev. Rel.}
  {\bfseries 6} (2003) 6},
  [\href{https://arxiv.org/abs/gr-qc/0306120}{{\ttfamily gr-qc/0306120}}].

\bibitem{Casals:2026cko}
M.~Casals, C.~Kavanagh, J.~Neef and A.~Ottewill, \emph{{High-order
  gravitational late-time tails in Kerr spacetime}},
  \href{https://arxiv.org/abs/2607.12151}{{\ttfamily 2607.12151}}.

\bibitem{Caron-Huot:2025tlq}
S.~Caron-Huot, M.~Correia, G.~Isabella and M.~Solon, \emph{{Gravitational Wave
  Scattering via the Born Series: Scalar Tidal Matching to $\mathcal{O}(G^7)$
  and Beyond}}, \href{http://dx.doi.org/10.1103/qd3c-nfz6}{\emph{Phys. Rev.
  Lett.} {\bfseries 135} (2025) 191601},
  [\href{https://arxiv.org/abs/2503.13593}{{\ttfamily 2503.13593}}].

\bibitem{Casals:2016soq}
M.~Casals, C.~Kavanagh and A.~C. Ottewill, \emph{{High-order late-time tail in
  a Kerr spacetime}},
  \href{http://dx.doi.org/10.1103/PhysRevD.94.124053}{\emph{Phys. Rev. D}
  {\bfseries 94} (2016) 124053},
  [\href{https://arxiv.org/abs/1608.05392}{{\ttfamily 1608.05392}}].

\bibitem{Casals:2015nja}
M.~Casals and A.~C. Ottewill, \emph{{High-order tail in Schwarzschild
  spacetime}}, \href{http://dx.doi.org/10.1103/PhysRevD.92.124055}{\emph{Phys.
  Rev. D} {\bfseries 92} (2015) 124055},
  [\href{https://arxiv.org/abs/1509.04702}{{\ttfamily 1509.04702}}].

\bibitem{Kosmopoulos:2025rfj}
D.~Kosmopoulos, D.~Perrone and M.~Solon, \emph{{Dynamical Love Numbers for
  Black Holes and Beyond from Shell Effective Field Theory}},
  \href{http://dx.doi.org/10.1103/mtqm-xz2k}{\emph{Phys. Rev. Lett.} {\bfseries
  136} (2026) 211401}, [\href{https://arxiv.org/abs/2512.04002}{{\ttfamily
  2512.04002}}].

\bibitem{Chakraborty:2025wvs}
S.~Chakraborty, V.~De~Luca, L.~Gualtieri and P.~Pani, \emph{{Dynamical Love
  numbers of black holes: theory and gravitational waveforms}},
  \href{https://arxiv.org/abs/2507.22994}{{\ttfamily 2507.22994}}.

\end{thebibliography}\endgroup
	
\end{document}